\newif\ifarxiv
\arxivtrue
\ifarxiv
  \documentclass[acmsmall,screen,nonacm]{acmart}
\else
  \documentclass[manuscript,screen,review]{acmart}
\fi
\usepackage{amsmath}
\usepackage{thmtools,thm-restate}
\usepackage{dsfont}
\usepackage{physics}
\usepackage{makecell}
\usepackage{algorithm}
\usepackage[noend]{algpseudocode}
\algrenewcommand\algorithmicrequire{\textbf{Input:}}
\algrenewcommand\algorithmicensure{\textbf{Output:}}
\newcommand{\midswap}{Mid-SWAP}
\newcommand{\midswapSC}{Mid-SWAP syndrome extraction}

\newcommand{\averageMLEDecoder}{Average-MLE decoder}
\newcommand{\marginalMatchingDecoder}{Marginal-Matching decoder}
\newcommand{\envelopeMLEDecoder}{Envelope-MLE decoder}

\newcommand{\envelopeBPFull}{Belief-Matching with Pauli Envelopes}

\newcommand{\envelopeBP}{BMPE}
\newcommand{\orAblation}{Independent-Prior Belief-Matching}

\newcommand{\ident}[0]{\mathds{1}}

\newcommand{\pler}{P_{\mathrm{LER}}}
\usepackage{mathtools}
\ifdefined\varnothing\else\usepackage{amssymb}\fi

\newcommand{\defaultEM}{Envelope-Matching}

\newcommand{\plerRound}{\varepsilon_{\mathrm{L}}}

\usepackage{multirow}
\usepackage{colortbl}
\usepackage[capitalise,nameinlink]{cleveref}
\crefname{section}{Sec.}{Secs.}
\Crefname{section}{Section}{Sections}
\crefname{figure}{Fig.}{Figs.}
\Crefname{figure}{Figure}{Figures}
\crefname{equation}{Eq.}{Eqs.}
\Crefname{equation}{Equation}{Equations}

\newtheorem{proposition}{Proposition}

\ifarxiv\else
  \setcopyright{none}
  \acmJournal{TQC}
\fi
\acmDOI{}
\acmISBN{}
\hypersetup{hypertexnames=false}

\begin{document}
\title[Belief-Matching with Pauli Envelopes]{Belief-Matching with
Pauli Envelopes for Atom-Loss Decoding on Surface Codes}
\author{Pengyu Liu}
\email{pengyul@andrew.cmu.edu}
\affiliation{%
  \institution{Carnegie Mellon University}
  \city{Pittsburgh}
  \state{Pennsylvania}
\country{USA}}

\author{Steve Yueran Cao}
\affiliation{%
  \institution{Carnegie Mellon University}
  \city{Pittsburgh}
  \state{Pennsylvania}
\country{USA}}

\author{Yunong Shi}
\affiliation{%
  \institution{QuEra Computing Inc.}
  \city{Boston}
  \state{Massachusetts}
\country{USA}}
\affiliation{%
  \institution{University of Michigan}
  \city{Ann Arbor}
  \state{Michigan}
\country{USA}}

\author{Umut A. Acar}
\affiliation{%
  \institution{Carnegie Mellon University}
  \city{Pittsburgh}
  \state{Pennsylvania}
\country{USA}}
\renewcommand{\shortauthors}{P. Liu, S. Y. Cao, Y. Shi, and U. A. Acar}
\begin{abstract}
  Atom loss is a common error source in neutral-atom computing.
With delayed loss detection, a missing atom is flagged only at readout,
leaving the time of loss unknown. Since an atom can be lost at most
once, its candidate loss times are mutually exclusive
(\emph{loss exclusivity}).
Recent work has shown that exploiting loss exclusivity improves error
correction but comes at the cost of efficiency.
Specifically, the Envelope-MLE algorithm of Liu et
al.\ can achieve asymptotically optimal loss
distance by enforcing loss exclusivity exactly, but requires
mixed-integer linear programming, which is NP-hard.
By approximating loss exclusivity, Liu et al.'s minimum-weight perfect
matching algorithm, \defaultEM{}, improves efficiency at the cost of
decoding accuracy.
This paper introduces \envelopeBPFull{} (\envelopeBP{}) to bridge the
accuracy--efficiency gap.
The algorithm incorporates loss exclusivity into belief propagation
and uses the posterior beliefs to weight the matching graph.
We attach one exclusivity factor to each flagged atom, derive efficient
update rules for it, and show that belief propagation with these updates
recovers the exact posterior marginals on acyclic factor graphs.
Compared to \defaultEM{},
\envelopeBP{} lowers the per-round logical error rate,
with reductions reaching $18.7\times$ on rotated surface-code memory
and $78.1\times$ on
repeated transversal-CNOT circuits under pure loss at $d=13$.
At code
distance $d=5$, \envelopeBP{} comes within a factor of two of the
Envelope-MLE algorithm in logical error rate while running
roughly 100 times faster.
Single-core decoding averages less than $0.41$~ms per
syndrome round on memory circuits up to $d=11$ and less than $0.79$~ms on
transversal CNOTs up to $d=9$, meeting the per-round throughput
required for real-time decoding on neutral-atom hardware.

\end{abstract}
\ccsdesc[500]{Hardware~Quantum error correction and fault tolerance}
\ccsdesc[500]{Theory of computation~Quantum computation theory}
\ccsdesc[300]{Mathematics of computing~Probabilistic inference problems}
\keywords{quantum error correction, atom loss, belief propagation,
minimum-weight perfect matching, neutral-atom quantum computing}
\maketitle

\section{Introduction}
\label{sec:introduction}

Quantum computers promise an exponential speedup for integer
factoring~\cite{shor1994algorithms}, practical advantages in simulating
quantum many-body systems in physics and
chemistry~\cite{daley2022practical}, and heuristic algorithms for
optimization~\cite{cerezo2021variational}.
Several hardware architectures are under development, including those
based on superconducting circuits~\cite{kjaergaard2020superconducting},
trapped ions~\cite{bruzewicz2019trapped}, and neutral
atoms~\cite{saffman2010quantum,henriet2020quantum}.

\begin{figure*}[t]
  \centering
  \includegraphics[width=\textwidth]{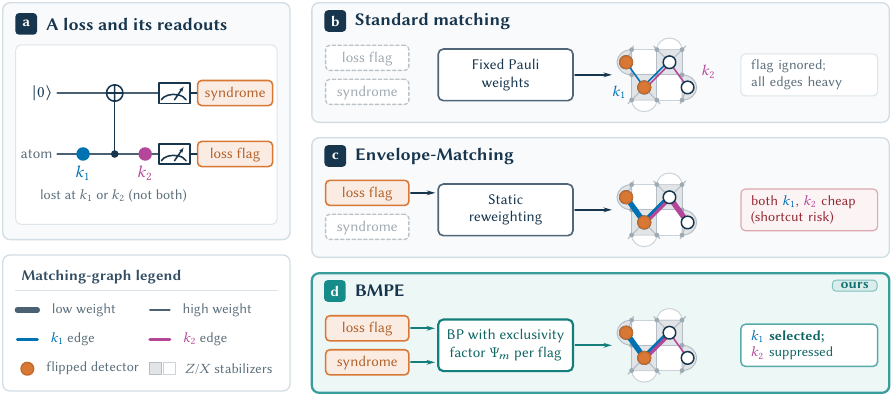}
  \caption{Overview of \envelopeBP{}.
    (a)~An atom lost before ($k_1$) or after ($k_2$) an entangling gate
    raises the same loss flag at readout, while the ancilla readout
    contributes to the syndrome.
    (b)--(d)~Resulting edge weights on a rotated surface-code
    $Z$-matching graph under a syndrome consistent with loss at $k_1$
    (thicker edges indicate lower weight, and the middle diagonal edge is
    shared by $k_1$ and $k_2$).
    (b)~Standard matching uses fixed Pauli weights and ignores the loss
    flag.
    (c)~\defaultEM{} statically lowers the weight of all candidate edges
    of the flagged atom from the flag alone, allowing MWPM to combine
    mutually exclusive loss locations.
    (d)~\envelopeBP{} runs BP over the syndrome and loss flags with one
    exclusivity factor $\Psi_m$ per raised flag, lowering the weight of
    the syndrome-supported $k_1$ edges while keeping the incompatible
    $k_2$ edge at high weight.}
  \Description{Left column: top panel a shows a two-qubit circuit in
    which an atom, lost before (k1) or after (k2) a CNOT onto an ancilla
    in state zero, produces a loss flag at readout while the ancilla
    readout gives the syndrome; below panel a sits a standalone
    matching-graph legend. Right column: three stacked horizontal rows b
    to d aligned by columns (inputs, weight engine, d=3 rotated
    surface-code Z-matching patch with the left two detectors flipped,
    and outcome). In b, standard matching ignores the flag and keeps all
    edges thin. In c, Envelope-Matching uses only the flag for static
    reweighting, making the left, middle, and right interior edges thick.
    In d, BMPE (highlighted in teal) feeds both flag and syndrome into BP
    with one exclusivity factor Psi_m per flag, keeping k1 and the shared
    middle edge thick while suppressing k2.}
  \label{fig:overview}
\end{figure*}

Experiments with neutral atoms in optical tweezers have demonstrated
arrays of thousands of
atoms~\cite{manetsch2025tweezer,chiu2025continuous},
high-fidelity parallel entangling gates~\cite{evered2023high}, coherent
mid-circuit atom transport~\cite{bluvstein2022quantum}, and transversal
logical gates across encoded
patches~\cite{bluvstein2024logical,reichardt2024logical,bluvstein2025architectural}.

Running large-scale quantum algorithms on these arrays requires
fault-tolerant quantum error correction~\cite{gottesman2024surviving}.
The surface code is a leading
candidate~\cite{dennis2002topological,fowler2012surface} due to its
two-dimensional locality, high threshold, and efficient decoding via
minimum-weight perfect matching
(MWPM)~\cite{edmonds1965paths,edmonds1965maximum,higgott2025sparse}.

In repeated rounds of surface-code error correction with alkali atoms,
Bluvstein et al.~\cite{bluvstein2025architectural} identified atom loss
as a major source of error. In these experiments, a loss is flagged only
at the readout that ends the atom's life cycle, which is called
\emph{delayed loss detection}~\cite{baranes2025leveraging}.
Between loss and readout, every gate involving the missing atom acts
as the identity,
generating correlated non-Pauli errors across surviving partner
qubits~\cite{yu2025locating,baranes2025leveraging,liu2026achieving}.

The resulting loss flag does not reveal when the loss occurred, so the
decoder must consider several possible loss locations
(\cref{fig:overview}). Although the Pauli
envelope~\cite{liu2026achieving}
represents each candidate loss location by a set of Pauli operators on
the loss-free circuit, a decoder cannot treat a flagged atom's candidate
locations as independent errors because they are mutually exclusive
(\emph{loss exclusivity}, illustrated in \cref{fig:overview}a).

Prior work on atom-loss decoding shows a trade-off between accuracy
and efficiency.
On the one hand, the \envelopeMLEDecoder{}~\cite{liu2026achieving}
uses a mixed-integer linear program (MILP) to find the most likely error
subject to per-atom exclusivity across the full detector set.
With \midswapSC{}~\cite{liu2026achieving}, which regularly replaces every
atom, the \envelopeMLEDecoder{} achieves the optimal \emph{loss distance}
and thus serves as an accuracy benchmark.
The loss distance is the power with which the logical
error rate (LER) falls with the loss rate, and its optimum is the code
distance $d$, up to an additive constant.
Solving the NP-hard MILP takes roughly $10^2$~ms per shot on a single
CPU core at $d=5$.

On the other hand, matching decoders such as
\defaultEM{}~\cite{liu2026achieving} and earlier marginal reweighting
schemes~\cite{gu2025fault,gu2024optimizing} decode on the target
observable's matching graph with static, flag-conditioned edge weights.
At $d=5$, \defaultEM{} decodes a shot in less than $1$~ms, more than two
orders of magnitude faster than the MILP.
Its accuracy is lower, however, because static reweighting neither uses
the syndrome to infer when a loss
occurred nor prevents MWPM from combining edges from mutually exclusive
loss locations of the same atom (\cref{fig:overview}c). This limits
\defaultEM{} to $2/3$ of the optimal loss distance~\cite{liu2026achieving}.

We introduce \envelopeBPFull{} (\envelopeBP{}) and show that it
narrows this accuracy--efficiency gap.
\envelopeBP{} incorporates exact local per-atom
loss exclusivity into belief propagation (BP) and combines it with a single
MWPM run (\cref{fig:overview}d).
Building on the belief-matching
framework~\cite{higgott2023improved}, BP runs over the full circuit
detector error model (DEM) and need not converge as a standalone
hard-decision decoder. Quantum Tanner graphs are degenerate and contain
short cycles, but a few sweeps still produce
syndrome-conditioned marginals that improve the MWPM edge weights.

To enforce per-atom loss exclusivity inside BP without exponential cost
or short cycles, we attach one local exclusivity factor per
raised flag to merged DEM variables. Candidate loss locations that touch
the same DEM mechanisms are grouped into loss classes. Modeling
each class with a uniform prior over its envelope makes its mechanisms
conditionally independent probability-$1/2$ flips, which reduces each
factor's sum-product update from exponential enumeration to closed-form
messages linear in the numbers of classes and touched mechanisms.
Because Pauli envelopes consist
of Pauli operators on the loss-free circuit, we reuse the circuit's
existing DEM mechanisms and combine background Pauli errors and flag
contributions via a local exclusive OR (XOR). This keeps the mechanism
set fixed across shots and avoids duplicate-mechanism $4$-cycles.

Across rotated surface-code memory ($d=5$--$13$) and repeated two-patch
transversal controlled-NOT (CNOT) circuits ($d=3$--$13$),
\envelopeBP{} lowers the per-round LER relative to \defaultEM{} at every
evaluated setting. The margin generally widens with code distance and
reaches $18.7\times$ on memory and $78.1\times$ on transversal CNOTs at
$d=13$.
At $d=5$, \envelopeBP{} closes $73\%$--$94\%$ of the per-round LER gap
between \defaultEM{} and the global MILP. On a single core, the MILP
takes about $90$--$180$ times as long per shot as \envelopeBP{}.
At larger distances, the per-round LER of \envelopeBP{} is at most
$2.31\times$ that of the MILP on memory
through $d=13$ and at most $6.92\times$ on transversal CNOTs through
$d=11$, with the MILP solved to a $0.1\%$ optimality gap. Single-core
whole-block decoding averages
less than $0.41$~ms per syndrome round on memory up to $d=11$ and less than
$0.79$~ms on transversal CNOTs up to $d=9$.
Because neutral-atom syndrome-extraction cycles operate on millisecond
timescales~\cite{bluvstein2025architectural}, this
per-round throughput is sufficient for real-time decoding.

\Cref{sec:background} reviews detectors, belief-matching,
delayed loss detection, Pauli envelopes, and prior atom-loss decoders.
\Cref{sec:method} presents the factor graph, the
closed-form exclusivity factor, and the decoding algorithm.
\Cref{sec:evaluation} reports numerical benchmarks and ablations,
\cref{sec:related} reviews related work,
and \cref{sec:discussion} discusses modeling approximations
and open questions. Proofs and complete numerical tables appear
in the appendices.

\section{Background}
\label{sec:background}

\subsection{Detector error models and belief propagation}
\label{sec:bp}

\begin{figure*}[t]
  \centering
  \includegraphics[width=\textwidth]{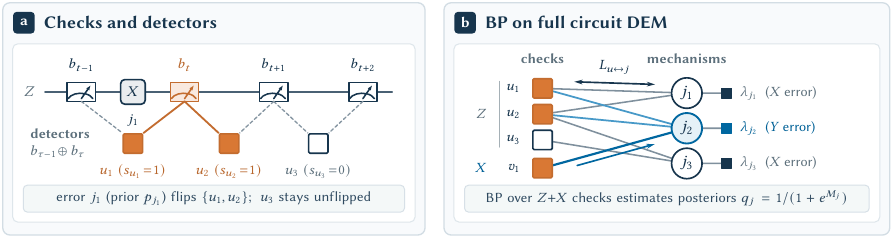}
  \caption{Detectors, the circuit DEM, and BP on a Pauli circuit.
    (a)~Repeated measurements of a $Z$ stabilizer check define parity
    detectors $u_1$, $u_2$, and $u_3$ between consecutive rounds. A
    bit-flip error before readout $b_t$ flips both adjacent
    parities, forming one DEM error mechanism $j_1$ of prior probability
    $p_{j_1}$ connected to $\{u_1,u_2\}$.
    (b)~The full circuit DEM forms a bipartite Tanner graph between all
    $Z$- and $X$-type detector checks and mechanism variables $e_j$
    (carrying prior LLRs $\lambda_j$, small filled squares), retaining
    cross-basis mechanisms such as data-qubit $Y$ errors ($j_2$) that
    couple $Z$ and $X$ checks. Sum-product BP exchanges LLR messages
    across this graph to estimate marginal flip probabilities
    $q_j=1/(1+e^{M_j})$.}
  \Description{Two panels side by side. Left: a Z check wire measured at
    rounds t-1, t, t+1, and t+2 with an X error before b_t, feeding two
    orange flipped detector squares u_1 and u_2 and one white unflipped
    detector square u_3. Right: a bipartite Tanner graph connecting Z
    checks u_1, u_2, u_3 and an X check v_1 on the left to three DEM
    mechanisms j_1, j_2, and j_3 with prior nodes on the right, where j_2
    is a Y error linked to u_1, u_2, and v_1, with arrows for LLR
  messages.}
  \label{fig:dem-bp}
\end{figure*}

Syndrome-extraction circuits measure stabilizer checks repeatedly across
rounds (\cref{fig:dem-bp}). A \emph{detector} $u$ is a parity of
check measurements (such as
two consecutive outcome bits $b_{t-1}\oplus b_t$ of the same check) that
evaluates to $0$ in the absence of errors, and the \emph{syndrome}
vector $s=(s_u)$ records which detectors flip ($s_u=1$,
\cref{fig:dem-bp}a). Under
circuit-level Pauli noise, physical fault locations with identical
effects are grouped into independent \emph{error mechanisms} $j$ of the
circuit DEM. Each mechanism $j$ is specified by its prior flip
probability $p_j$, the subset of detectors it flips, and whether it
flips the logical observable (together forming its
\emph{detector-observable pattern}). For example, an $X$ error
immediately before a repeated $Z$-check readout $b_t$ flips both adjacent
parities $u_1$ and $u_2$, forming one mechanism connected to
$\{u_1,u_2\}$ (\cref{fig:dem-bp}a), whereas a data-qubit $Y$ error flips
both $Z$- and $X$-type checks (\cref{fig:dem-bp}b). Writing
$e=(e_j)$ with $e_j\in\{0,1\}$ for the mechanism indicators and $H$ for
the detector-mechanism incidence matrix ($H_{uj}=1$ if mechanism $j$
flips detector $u$, and $0$ otherwise) gives $s=He\bmod2$.

Sum-product BP~\cite{pearl1988probabilistic,kschischang2001factor}
estimates marginal flip probabilities given $s$ by passing log-likelihood
ratio (LLR) messages $L_{j\to u}$ and $L_{u\to j}$ along the bipartite
\emph{Tanner graph} between detector checks $u$ and mechanism variables
$j$ (\cref{fig:dem-bp}b),
with neighborhoods $N(u)=\{j:H_{uj}=1\}$ and $N(j)=\{u:H_{uj}=1\}$.
Positive LLRs favor bit~$0$ (no flip), and mechanism $j$ carries prior
LLR $\lambda_j=\log[(1-p_j)/p_j]$. In each sweep, variable
nodes and check nodes exchange messages in turn. A variable node adds its
prior and the LLRs from all other checks,
\begin{equation}
  L_{j\to u}=\lambda_j+\sum_{u'\in N(j)\setminus\{u\}}L_{u'\to j}.
  \label{eq:bp-variable}
\end{equation}
A check node works with biases instead of LLRs. The function
\begin{equation}
  \beta(x)=\tanh\frac{x}{2}
  \label{eq:bias}
\end{equation}
maps an LLR $x$ to the bias $\Pr(0)-\Pr(1)\in[-1,1]$ ($+1$ for a
certain $0$, $-1$ for a certain $1$, and $0$ for a $1/2$ fair coin).
The bias of a bit $e$ is the expectation of $(-1)^{e}$. For independent
bits $e_1,\dots,e_n$ with LLRs $x_1,\dots,x_n$, the expectation of the
product factorizes, which gives the \emph{parity-bias rule}
\begin{equation}
  \Pr\Bigl(\bigoplus_i e_i=0\Bigr)-\Pr\Bigl(\bigoplus_i e_i=1\Bigr)
  =\prod_{i}\beta(x_i).
  \label{eq:parity-bias}
\end{equation}
Check $u$ requires the mechanisms in $N(u)$ to have parity $s_u$, so
mechanism $j$ must equal $s_u$ plus the parity of the others modulo~$2$.
Applying \cref{eq:parity-bias} to the other mechanisms gives the check
message
\begin{equation}
  \beta(L_{u\to j})=(-1)^{s_u}\prod_{j'\in N(u)\setminus\{j\}}
  \beta(L_{j'\to u}).
  \label{eq:bp-check}
\end{equation}
The posterior LLR
$M_j=\lambda_j+\sum_{u\in N(j)}L_{u\to j}$ maps to the marginal flip probability $q_j=1/(1+e^{M_j})$. BP
\emph{converges}
when its hard decisions (predicting a flip whenever $M_j<0$) reproduce
the syndrome $s$. Although exact on
trees, standalone BP often fails to
converge on surface and quantum low-density parity-check (LDPC) codes
because of short cycles and stabilizer
degeneracy~\cite{poulin2008iterative,roffe2020decoding,panteleev2021degenerate}.

On the surface code, restricting the DEM to checks of one basis (such as
$Z$-type checks for a logical $Z$ observable) yields a graphlike
\emph{matching graph} in which every mechanism flips one or two checks
(boundary or interior edges). MWPM~\cite{edmonds1965paths,edmonds1965maximum,higgott2025sparse}
can then pair flipped checks in polynomial time, at the cost of discarding
correlations with the opposite check basis.
Belief-matching~\cite{higgott2023improved} instead uses BP's soft
posteriors to reweight MWPM. It first runs BP on the full circuit DEM over
all $X$- and $Z$-type detectors (\cref{fig:dem-bp}b). It then projects the
resulting posteriors $q_j$ onto the target observable's matching graph and
merges parallel mechanisms on each edge $\ell$ into an edge flip
probability $q_\ell$ with weight
$w_\ell=-\log q_\ell$~\cite{higgott2023improved}.

\subsection{Delayed loss detection and the Pauli envelope}
\label{sec:atom-loss}

\begin{figure*}[t]
  \centering
  \includegraphics[width=\textwidth]{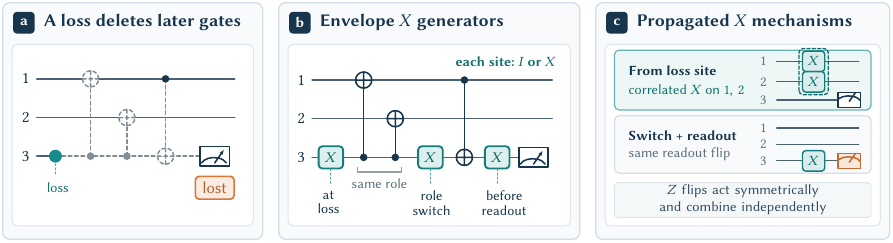}
  \caption{Constructing the Pauli envelope of a single atom loss, shown
    for $X$ generators.
    (a)~Atom $3$ acts as CNOT control onto $1$ and $2$ and then as CNOT
    target from $1$. Losing $3$ beforehand deletes all three CNOTs
    (dashed), and its readout reports it lost.
    (b)~On the loss-free circuit, the $X$ part of the envelope is
    generated by optional $X$ insertions ($I$ or $X$) at the loss, when
    $3$ switches role from control to target, and before readout, with no
    new generator between consecutive same-role CNOTs.
    (c)~Propagating the loss-site generator spreads a correlated $X$
    operator onto $1$ and $2$ (while $1\to 3$ cancels it on $3$), and the
    role-switch and readout generators induce the same flip of $3$'s
    readout and collapse into one DEM mechanism. $Z$ generators at the
    same sites propagate symmetrically from target to control and combine
    independently.}
  \Description{Three panels in a row. Left: a circuit on qubits 1, 2,
    and 3; qubit 3 is lost before two CNOTs controlled by 3 onto 1 and 2
    and a third CNOT from 1 onto 3, so all three CNOTs are dashed and
    readout of 3 says lost. Middle: the loss-free circuit with three teal
    X generator boxes on wire 3 at the loss, at the role switch before
    the third CNOT, and before readout, while the first two CNOTs are
    bracketed as same role. Right: two cards showing the propagated DEM
    mechanisms: correlated X on qubits 1 and 2 from the loss site, and a
    merged readout flip on 3 from the role switch and readout, with a
    note that Z flips act symmetrically and combine independently.}
  \label{fig:envelope-circuit}
  \label{fig:midswap-envelope}
\end{figure*}

In alkali-atom quantum processors~\cite{bluvstein2025architectural},
loss-resolving readout distinguishes $\ket{0}$, $\ket{1}$,
and atom loss only when an atom is measured. We adopt the model of
Refs.~\cite{baranes2025leveraging,liu2026achieving}, illustrated in
\cref{fig:envelope-circuit}: once an atom is
lost, every subsequent gate involving it is deleted, and its
loss-resolving readout heralds that the atom was lost
(\cref{fig:envelope-circuit}a). We index the measurements by $m$.
Between initialization and readout, the atom traverses a sequence of
candidate loss locations $k$. The loss-resolving readout
$r_m\in\{0,1\}$, collected into
$r=(r_m)$, reports the measured atom as lost when $r_m=1$ (a
\emph{raised flag}) without revealing when
the loss occurred (i.e., $k$ is not revealed). When $r_m=1$, we also
refer to $m$ itself as a flag. To prevent losses on data qubits from
accumulating across rounds, atom-replenishment circuits such as
\midswapSC{}~\cite{liu2026achieving} swap data and ancilla traps
mid-round so that every atom is measured and replaced within two rounds.

Because gate deletion is non-Pauli and
correlates surviving partner qubits, atom loss cannot be represented as a
single mechanism of the loss-free DEM~\cite{liu2026achieving}. Instead,
the \emph{Pauli envelope}~\cite{liu2026achieving} over-approximates a
loss at location $k$ by a set of Pauli operators on the loss-free
circuit whose detector-observable outcomes under any background Pauli
error cover every outcome of the physical gate-deleted circuit.
Specifically, this set is generated by placing optional $X$ and $Z$
operators (spanning $\{I,X,Y,Z\}$ at each site) on the lost atom. The sites
are the loss location $k$, after each subsequent Hadamard gate,
before each CNOT where the atom switches between control and target, and
immediately before readout. Consecutive CNOTs in which the atom keeps the
same role need no new generator between them (\cref{fig:envelope-circuit}b). Propagating these generators through
the loss-free circuit produces correlated Pauli operators on partner
qubits, while generators that flip the same readouts or detectors
correspond to the same DEM error mechanism
(\cref{fig:envelope-circuit}c).  Because an atom is lost at most
once, a raised flag's envelope is the union of location envelopes over
its mutually exclusive candidate locations, whereas envelopes of
distinct lost atoms compose like ordinary Pauli errors.

\subsection{Prior atom-loss decoders}
\label{sec:prior-decoders}

Early decoders approximate atom loss by a DEM of independent error
mechanisms, conditioned on the loss flags. The
\averageMLEDecoder{}~\cite{baranes2025leveraging} adds the patterns of
each candidate single loss as independent mechanisms. The
\marginalMatchingDecoder{}~\cite{gu2025fault,gu2024optimizing},
originally designed for erasure qubits, injects depolarizing errors
weighted by marginal loss probabilities. Because the
mechanisms are independent, this approximation loses the exclusivity
constraint entirely: one flag can contribute errors from several
candidate locations at once. Both decoders are therefore limited to
half of the optimal loss distance~\cite{liu2026achieving}.

Decoders based on the Pauli envelope retain this constraint, either
exactly or approximately. The
\envelopeMLEDecoder{}~\cite{liu2026achieving} enforces it exactly and
globally across the full detector set. It solves a MILP
over all $X$- and $Z$-type detectors that selects exactly one
detector-observable pattern per raised flag, together with background Pauli
mechanisms, to match the syndrome $s$. The program minimizes
the sum of Pauli LLR costs and negative log-probabilities of the chosen
flag patterns.
On \midswapSC{}, it attains the optimal loss
distance, at the cost of solving an NP-hard
integer program on every shot.

\defaultEM{}~\cite{liu2026achieving} approximates the constraint within
matching. Before running MWPM, it adjusts edge weights statically from the
flags $r$ on the $Z$-type matching graph of a logical $Z$ observable. By
assigning positive weights scaled to the background Pauli weight, it
penalizes the use of multiple edges per flag, and it provably reaches
$2/3$ of the optimal loss distance under the analytical weight assignment of
Ref.~\cite{liu2026achieving}.

\section{\envelopeBPFull{}}
\label{sec:method}
This section introduces \envelopeBP{}, which augments BP on the full
loss-free DEM with one local exclusivity factor per raised loss flag and
uses the resulting posteriors to weight a single MWPM solve on the target
observable's matching graph~\cite{higgott2023improved}.

\subsection{Merged DEM mechanisms and the exclusivity factor}
\label{sec:merged}
\label{sec:exclusivity}

Because a Pauli envelope is a collection of Pauli operators on the
loss-free circuit, propagating any candidate loss
location's envelope generators through the circuit maps directly onto
existing mechanisms of the full loss-free DEM
(\cref{fig:envelope-circuit}c). Reusing these
DEM mechanisms directly---rather than adding separate loss-mechanism
nodes to the checks---keeps the mechanism set and detector-variable
Tanner graph fixed across shots while naturally avoiding
duplicate-mechanism $4$-cycles along which BP would double-count syndrome
evidence.

\begin{figure*}[t]
  \centering
  \includegraphics[width=\textwidth]{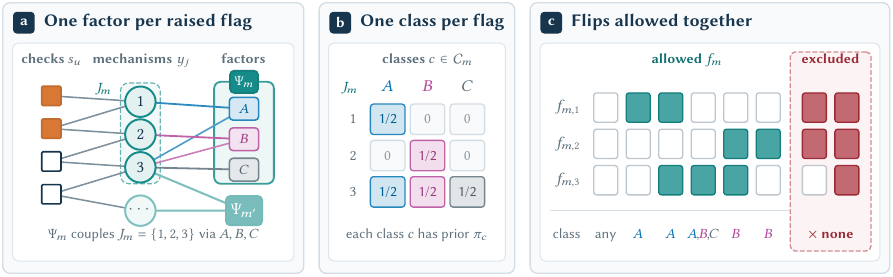}
  \caption{Augmented Tanner graph and exclusivity factor $\Psi_m$ for a
    raised flag touching $J_m=\{1,2,3\}$ with classes $A=\{1,3\}$,
    $B=\{2,3\}$, and $C=\{3\}$.
    (a)~Detector checks $s_u$ (squares, with flipped checks in orange)
    connect to merged mechanism variables $y_j$ (circles), while each
    raised flag attaches a factor $\Psi_m$ coupling its class nodes
    $A,B,C$ to $J_m$ ($\Psi_{m'}$ shares mechanism~$3$).
    (b)~Within-class flip probabilities ($1/2$ on $j\in c$, $0$ on
    $J_m\setminus c$) across classes $c\in\mathcal{C}_m$ of prior $\pi_c$.
    (c)~Support of $\Psi_m(f_m)$ over the eight binary vectors $f_m$
    (filled cells denote $f_{m,j}=1$): subsets of $A$, $B$, or $C$ are
    allowed, whereas joint flips of $1$ and $2$ are excluded.}
  \Description{Three panels in a row.
    Panel a shows a three-column Tanner graph connecting detector checks,
    merged mechanism variables 1, 2, 3, and exclusivity factors Psi_m
    (opened to show internal class nodes A, B, C connected to {1,3},
    {2,3}, and {3}) and Psi_m'.
    Panel b shows a 3-by-3 matrix of conditional flip probabilities (1/2
    or 0) for mechanisms 1, 2, 3 across three loss classes A, B, and C.
    Panel c shows eight columns of three cells for f_m = (f_{m,1},
    f_{m,2}, f_{m,3}): six are allowed and labeled with their containing
    classes, and the two with joint flips of 1 and 2 are highlighted in
    red as excluded.}
  \label{fig:class-inference}
\end{figure*}

\Cref{fig:class-inference} illustrates how each raised flag couples
to these DEM mechanisms. A measured atom $m$ traverses several candidate
loss locations before
readout, and distinct candidate locations can map to the same subset $c$
of DEM mechanisms. Although the syndrome cannot distinguish
which of those locations lost the atom, distinguishing them is
unnecessary for decoding because they affect every detector and the
logical observable identically. We therefore group locations sharing the
same mechanism subset into a single \emph{loss class}, denoted directly
by $c$. We write $\mathcal{C}_m$ for the set of loss classes of
measurement $m$ and $J_m=\bigcup_{c\in\mathcal{C}_m}c$ for all DEM
mechanisms touched by $m$'s envelope (\cref{fig:class-inference}a,b).

In a given shot, a DEM mechanism $j$ can be flipped either by a
background Pauli error, indicated by $e_j\in\{0,1\}$ (with prior
probability $p_j$), or by the Pauli envelope of a lost atom. For each
raised flag $m$ ($r_m=1$) and each mechanism $j\in J_m$ in its envelope,
we define the binary indicator $f_{m,j}\in\{0,1\}$, which equals $1$ if
flag $m$'s envelope flips mechanism $j$ and $0$ otherwise. We collect
flag $m$'s indicators into $f_m=(f_{m,j})_{j\in J_m}$
(\cref{fig:class-inference}c). Every detector check and the
logical observable depend on $e_j$ and the indicators $f_{m,j}$ of
raised flags touching $j$ (\cref{fig:class-inference}a) only through
their modulo-$2$ sum. We therefore define the \emph{merged mechanism variable}
$y_j=e_j\oplus\bigoplus_{m}f_{m,j}$ (summing over raised flags $m$ with
$j\in J_m$) and expose only $y_j$ to the detector checks.

Atom losses occur independently across measurements, so the raised flags'
indicators $f_m$ are independent given the loss readouts $r$, with one
local prior $\Psi_m(f_m)=P(f_m\mid r_m=1)$ per raised flag (unraised
measurements with $r_m=0$ contribute no factor). Because each atom is
lost at most
once, a raised flag ($r_m=1$) realizes one loss class
$c\in\mathcal{C}_m$, with prior probability $\pi_c$ computed via Bayes'
rule from the per-location first-loss probabilities
(\cref{app:class-priors}). Within class $c$, the Pauli envelope
specifies which mechanisms $j\in c$ can flip, not their probabilities. We
assign a uniform distribution over all $2^{|c|}$ combinations in $c$,
equivalently flipping each $j\in c$ independently with probability $1/2$
while fixing all $j\in J_m\setminus c$ to zero
(\cref{fig:class-inference}b). Choosing this uniform within-class prior
has two benefits. First, conditional independence inside each class yields
closed-form BP messages (\cref{eq:message}). Second, on the memory and
transversal-CNOT circuits studied here it reproduces the exact physical
detector-observable distribution of every tested single-loss location
when there is no background Pauli noise (\cref{app:verification}).

Marginalizing over the latent class $c$ gives the \emph{exclusivity
factor}
\begin{equation}
  \label{eq:factor}
  \Psi_m(f_m)=\sum_{c\in\mathcal{C}_m}
  \pi_c\,2^{-|c|}\prod_{j\in J_m\setminus c}\ident\{f_{m,j}=0\},
\end{equation}
where $\ident\{\cdot\}\in\{0,1\}$ is the indicator function.
\Cref{eq:factor} assigns positive probability to a subset of
simultaneous flips in $f_m$ if and only if at least one class
$c\in\mathcal{C}_m$ contains the entire subset. For example, in
\cref{fig:class-inference}b,c, flag $m$ touches
$J_m=\{1,2,3\}$ with three classes $\mathcal{C}_m=\{A,B,C\}$ given by
$A=\{1,3\}$, $B=\{2,3\}$, and $C=\{3\}$. Of the $2^3=8$ configurations of
$f_m$, $\Psi_m$ allows the six
subsets contained in $A$, $B$, or $C$ (including the all-zero outcome,
since probability-$1/2$ flips can land on zero) and excludes the two
configurations where $1$ and $2$ flip together. For instance, flipping
only mechanism~$3$, $f_m=(0,0,1)$, satisfies $f_{m,j}=0$ outside every
class and therefore collects weight from all three classes in
\cref{eq:factor}, giving
$\Psi_m(0,0,1)=\pi_A 2^{-2}+\pi_B 2^{-2}+\pi_C
2^{-1}=\tfrac14\pi_A+\tfrac14\pi_B+\tfrac12\pi_C$ ($1/3$ when
$\pi_A=\pi_B=\pi_C=1/3$), whereas $(1,0,1)$ receives $\tfrac14\pi_A$
from~$A$ alone and $(1,1,0)$ receives $\Psi_m(1,1,0)=0$. Because $(1,0,0)$ and
$(0,1,0)$ are allowed while their modulo-$2$ sum $(1,1,0)$ is excluded,
this support constraint cannot be expressed by independent mechanism
priors or linear parity checks.

Combining the exclusivity factors with the background Pauli priors under
the detector parity constraints, Bayes' rule gives the joint posterior
over background errors $e$ and raised-flag indicators $f=(f_m)$ given
the observed syndrome $s$ and loss readouts $r$,
\begin{equation}
  \label{eq:joint}
  P(e,f\mid s,r)\propto
  \prod_j p_j^{e_j}(1-p_j)^{1-e_j}
  \prod_{m:\,r_m=1}\Psi_m(f_m)\,\ident\{Hy=s\bmod2\},
\end{equation}
with $y=(y_j)$. The three
terms on the right-hand side represent the independent background Pauli
priors, the per-flag exclusivity factors, and the parity constraint
requiring the net flips $y$ to reproduce the observed syndrome $s$. By
the defining property of the Pauli envelope~\cite{liu2026achieving},
\cref{eq:joint}
covers every detector-observable outcome reachable by the physical
gate-deleted circuit.

\begin{figure*}[t]
  \centering
  \includegraphics[width=\textwidth]{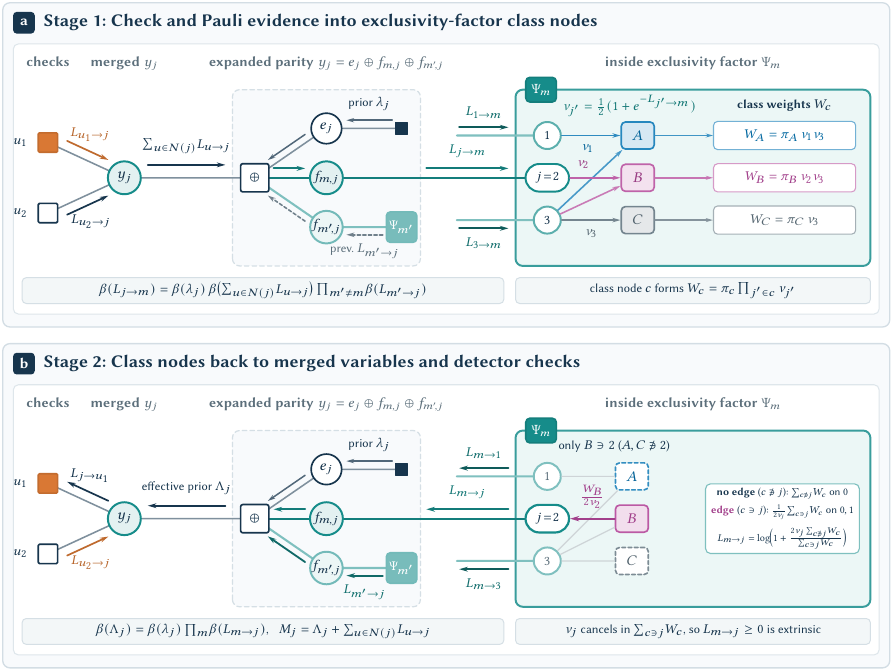}
  \caption{Two-stage BP sweep across a merged mechanism $y_j$ (expanded
    at local XOR node $\oplus$) and exclusivity factor $\Psi_m$ for the
    flag of \cref{fig:class-inference}.
    (a)~\emph{Stage~1 (into $\Psi_m$).} Combining detector-check
    messages, static prior $\lambda_j$, and the messages $L_{m'\to j}$ of other flags from the previous sweep (dashed) at $\oplus$ gives the extrinsic inputs
    $L_{j\to m}$ (\cref{eq:factor-input}, highlighted for $j=2$), whose
    likelihood factors $\nu_{j'}$ form the class weights $W_c$
    (\cref{eq:class-weight}).
    (b)~\emph{Stage~2 (back to checks).} For target $j=2$, comparing
    disconnected classes $c\not\ni 2$ ($A,C$, dashed) against connected
    classes $c\ni 2$ ($B$, solid) yields the return message $L_{m\to j}$
    (\cref{eq:message}), updating the effective prior LLR $\Lambda_j$
    (\cref{eq:intrinsic}) for the detector-check sweep and posterior
    $M_j$.}
  \Description{Two stacked horizontal diagrams tracing Stage 1 (left to
    right) and Stage 2 (right to left). The left half shows detector checks
    u_1 and u_2, merged variable y_j, and an expanded parity node (+)
    connected to Pauli variable e_j, envelope variable f_{m,j}, and
    sibling flag Psi_m'. The right half opens Psi_m as a bipartite graph
    connecting mechanism nodes 1, 2, 3 to loss-class nodes A, B, and C,
    showing nu factors multiplying into class weights W_A, W_B, W_C in
    Stage 1 and connected versus disconnected class nodes forming L_{m->j}
    in Stage 2.}
  \label{fig:factor-messages}
\end{figure*}

\subsection{Closed-form belief-propagation updates}
\label{sec:messages}
\label{sec:example}

BP on \cref{eq:joint} exchanges messages between the detector checks and
the merged mechanism variables $y_j$, and between the merged variables and the
exclusivity factors $\Psi_m$ (\cref{fig:factor-messages}). The check
messages are the standard ones of \cref{eq:bp-check}. We first give the
messages into and out of the merged variables, which also follow from the
parity-bias rule, and then derive the update of $\Psi_m$.

For each mechanism $j$ touched by a raised flag, the relation
$y_j=e_j\oplus\bigoplus_{m}f_{m,j}$ forms a local XOR node $\oplus$
linking $y_j$ (which receives detector-check messages
$\sum_{u\in N(j)}L_{u\to j}$), the background Pauli flip $e_j$ (prior LLR
$\lambda_j$), and the touching flag indicators $f_{m,j}$
(\cref{fig:factor-messages}). Rewriting this parity constraint as
$f_{m,j}=y_j\oplus e_j\oplus\bigoplus_{m'\neq m}f_{m',j}$, the
parity-bias rule (\cref{eq:parity-bias}) gives the extrinsic LLR $L_{j\to m}$
entering $\Psi_m$ (\cref{fig:factor-messages}a) by multiplying the
incoming biases from all branches of $\oplus$ except flag $m$ itself:
\begin{equation}
  \label{eq:factor-input}
  \beta(L_{j\to m}) = \beta(\lambda_j)\,
  \beta\Bigl(\sum_{u\in N(j)}L_{u\to j}\Bigr)
  \prod_{m'\neq m}\beta(L_{m'\to j}),
\end{equation}
where $m'$ ranges over all other raised flags touching $j$. Here
$L_{j\to m}$ summarizes how strongly the background prior, detector
checks, and other raised flags jointly favor $f_{m,j}=0$ over
$f_{m,j}=1$.

Once every touching exclusivity factor $\Psi_m$ returns its updated LLR
$L_{m\to j}$ (\cref{fig:factor-messages}b, derived in
\cref{eq:class-weight,eq:message} below), the XOR node sends an
\emph{effective prior LLR} $\Lambda_j$ back toward $y_j$ in place of the
bare Pauli prior $\lambda_j$. Applying \cref{eq:parity-bias} to
$y_j=e_j\oplus\bigoplus_{m}f_{m,j}$ in the reverse direction---omitting
the detector-check branch on $y_j$ while combining $e_j$ with all raised
flags $m$ touching $j$---gives
\begin{equation}
  \label{eq:intrinsic}
  \beta(\Lambda_j) = \beta(\lambda_j)\prod_{m}\beta(L_{m\to j}),
\end{equation}
before the check messages $\sum_{u\in N(j)}L_{u\to j}$ are added to
$\Lambda_j$ to form the posterior LLR $M_j$ (\cref{alg:envelope-bp}).

It remains to compute the messages $L_{m\to j}$ that $\Psi_m$ returns.
Unlike the parity updates above, a generic sum-product update of $\Psi_m$
sums over all $2^{|J_m|}$ binary states of $f_m$, which costs
$O(|J_m|\,2^{|J_m|})$ operations per flag. The class structure of
\cref{eq:factor} avoids this enumeration. We derive a closed form in two
stages, first the weight of each loss class and then the outgoing messages,
which together take $O(|\mathcal{C}_m|\,|J_m|)$ operations.

Inside $\Psi_m$, by definition of the incoming LLR $L_{j\to m}$
(\cref{eq:factor-input}), the external message on each $j\in J_m$
weights $f_{m,j}=1$ relative to $f_{m,j}=0$ by $e^{-L_{j\to m}}$. Up to
an overall constant factor on each $j$ (which cancels in the outgoing
log-ratio of \cref{eq:message}), each binary state
$f_{m,j}\in\{0,1\}$ therefore carries relative external weight
$e^{-L_{j\to m}f_{m,j}}$. Under \cref{eq:factor}, class $c$ fixes
$f_{m,j'}=0$ for every $j'\in J_m\setminus c$ and assigns
probability $2^{-|c|}$ to each binary assignment of
$(f_{m,j'})_{j'\in c}\in\{0,1\}^{|c|}$. Because the mechanisms $j'\in c$
flip independently, the sum of their external weights over all $2^{|c|}$
combinations inside class $c$ factors into a $|c|$-term product
(Stage~1, \cref{fig:factor-messages}a). This gives the unnormalized class
weight
\begin{equation}
  \label{eq:class-weight}
  \begin{aligned}
    W_c
    &= \sum_{f_m\in\{0,1\}^{|J_m|}}
    \pi_c\,2^{-|c|}
    \biggl(\prod_{j'\in J_m\setminus c}\ident\{f_{m,j'}=0\}\biggr)
    \prod_{j'\in J_m}e^{-L_{j'\to m}f_{m,j'}} \\
    &= \pi_c\,2^{-|c|}\!\!\sum_{(f_{m,j'})_{j'\in c}\in\{0,1\}^{|c|}}
    \prod_{j'\in c}e^{-L_{j'\to m}f_{m,j'}} \\
    &= \pi_c\prod_{j'\in c}\biggl(\frac12\sum_{f_{m,j'}\in\{0,1\}}
    e^{-L_{j'\to m}f_{m,j'}}\biggr)
    = \pi_c\prod_{j'\in c}\nu_{j'},
    \qquad
    \nu_j=\tfrac12\bigl(1+e^{-L_{j\to m}}\bigr),
  \end{aligned}
\end{equation}
where $\nu_j$ is the likelihood ratio of the incoming evidence between flipping
$j$ with probability $1/2$ and fixing $f_{m,j}=0$.

In Stage~2 (\cref{fig:factor-messages}b), the extrinsic message
$L_{m\to j}$ to mechanism $j\in J_m$ is the log-ratio of the total
weights supporting $f_{m,j}=0$ versus $f_{m,j}=1$ aggregated over all
other mechanisms $j'\neq j$ (excluding $j$'s own incoming factor
$\nu_j$). Every class $c\not\ni j$ fixes $f_{m,j}=0$, contributing $W_c$
(already independent of $\nu_j$) to $f_{m,j}=0$ and $0$ to $f_{m,j}=1$.
Every class $c\ni j$ has remaining weight
$\pi_c\prod_{j'\in c\setminus\{j\}}\nu_{j'}=W_c/\nu_j$, which it splits
equally ($\frac{1}{2\nu_j}W_c$ each) between the probability-$1/2$
outcomes $f_{m,j}=0$ and $f_{m,j}=1$. The closed-form sum-product message is
therefore
\begin{equation}
  \label{eq:message}
  \begin{aligned}
    L_{m\to j}
    &= \log\frac{\sum_{f_m:\,f_{m,j}=0}\Psi_m(f_m)\prod_{j'\neq
    j}e^{-L_{j'\to m}f_{m,j'}}}
    {\sum_{f_m:\,f_{m,j}=1}\Psi_m(f_m)\prod_{j'\neq j}e^{-L_{j'\to m}f_{m,j'}}}\\
    &= \log\frac{\frac{1}{2\nu_j}\sum_{c\ni j}W_c+\sum_{c\not\ni j}W_c}
    {\frac{1}{2\nu_j}\sum_{c\ni j}W_c}
    = \log\left(1+
    \frac{2\nu_j\sum_{c\not\ni j}W_c}{\sum_{c\ni j}W_c}\right).
  \end{aligned}
\end{equation}
Each outgoing message $L_{m\to j}$ is extrinsic (independent of
$L_{j\to m}$, since $\nu_j$ cancels against $\sum_{c\ni j}W_c$) and
satisfies $L_{m\to j}\ge0$. Forming all $W_c$ and their sum
$W_{\mathrm{tot}}=\sum_{c\in\mathcal{C}_m}W_c$, then accumulating
$S_j=\sum_{c\ni j}W_c$ and $\sum_{c\not\ni j}W_c=W_{\mathrm{tot}}-S_j$,
evaluates all outgoing messages of $\Psi_m$ in
$O(|\mathcal{C}_m|\,|J_m|)$ operations.

Together, \cref{eq:factor-input,eq:intrinsic,eq:class-weight,eq:message}
cover both the Pauli and the loss-dominated regimes. When no
raised flag touches $j$, the empty product in \cref{eq:intrinsic} gives
$\Lambda_j=\lambda_j$, reducing to standard Pauli BP. When a flag $m$ is
raised, flip evidence ($L_{j\to m}<0$) gives $\nu_j>1$ and increases
the weight of every class containing $j$, whereas non-flip evidence
($L_{j\to m}\to+\infty$)
sends $\nu_j\to\frac12$, halving a class's weight per unused mechanism.
In \cref{eq:message}, $L_{m\to j}$ compares the weight
$\sum_{c\not\ni j}W_c$ of competing classes excluding $j$ against the
remaining weight $(\sum_{c\ni j}W_c)/\nu_j$ of classes containing $j$.

Whenever the combined graph of detector checks,
merged variables, and exclusivity factors is a forest, these updates
converge to the exact posteriors of \cref{eq:joint} (\cref{prop:tree}
in \cref{app:proof-tree}).

To illustrate one round of factor messages, take the flag of
\cref{fig:class-inference,fig:factor-messages} ($A=\{1,3\}$, $B=\{2,3\}$,
$C=\{3\}$) with equal priors $\pi_c=1/3$. Suppose incoming evidence
makes a flip of mechanism~$1$ seven times as likely as no flip
($e^{-L_{1\to m}}=7$, so $\nu_1=4$) with no evidence on~$2$ or~$3$
($\nu_2=\nu_3=1$). Stage~1 (\cref{eq:class-weight}) gives the class weights
\begin{equation}
  \label{eq:example-weights}
  W_A=\pi_A\nu_1\nu_3=\tfrac43,\qquad
  W_B=\pi_B\nu_2\nu_3=\tfrac13,\qquad
  W_C=\pi_C\nu_3=\tfrac13.
\end{equation}
Only class~$A$ can flip mechanism~$1$, so the evidence makes $A$ four times
as likely as $B$ or $C$. Stage~2 (\cref{eq:message}) then gives
\begin{equation}
  \label{eq:example}
  \begin{aligned}
    L_{m\to 1}&=\log\Bigl(1+\frac{2\nu_1(W_B+W_C)}{W_A}\Bigr)
    =\log\Bigl(1+\frac{2\cdot 4\cdot 2/3}{4/3}\Bigr)=\log 5,\\
    L_{m\to 2}&=\log\Bigl(1+\frac{2\nu_2(W_A+W_C)}{W_B}\Bigr)
    =\log\Bigl(1+\frac{2\cdot 1\cdot 5/3}{1/3}\Bigr)=\log 11,\\
    L_{m\to 3}&=\log\Bigl(1+\frac{2\nu_3\cdot 0}{W_A+W_B+W_C}\Bigr)=0.
  \end{aligned}
\end{equation}
The corresponding flip probabilities $1/(1+e^{L_{m\to j}})$ are $1/6$,
$1/12$, and $1/2$. These values can be read off directly. For the lost atom to flip
mechanism~$j$, its loss class must contain $j$, and $j$ must then flip,
which happens with probability $1/2$. The flip probability is therefore
half the probability that the loss class contains $j$. Because the message
is extrinsic, this class probability uses only the evidence on the other
mechanisms:
\begin{itemize}
  \item Mechanism~$1$ belongs only to~$A$. Without its own evidence, the three
    classes are equally likely, which gives
    $\frac13\cdot\frac12=\frac16$. The message does not return to
    mechanism~$1$ the evidence that it supplied.
  \item Mechanism~$2$ belongs only to~$B$. The evidence on mechanism~$1$ lowers the
    probability of $B$ from $1/3$ to $W_B/(W_A+W_B+W_C)=1/6$, which
    gives $\frac16\cdot\frac12=\frac1{12}$. This is how exclusivity acts: a
    likely flip of~$1$ makes a flip of~$2$ less likely, and the
    probability tends to $0$ as the evidence for~$1$ grows.
  \item Mechanism~$3$ belongs to every class, so it flips with probability
    $1/2$ wherever the atom was lost.
\end{itemize}

\begin{algorithm}[t]
  \caption{\envelopeBP{} circuit preprocessing (once per circuit)}
  \label{alg:preprocessing}
  \small
  \begin{algorithmic}[1]
    \Require circuit with loss-resolving measurements and target logical
    observable
    \Ensure full loss-free DEM, per-measurement classes and priors
    $\{(\mathcal{C}_m,J_m,\{\pi_c\})\}$, matching graph
    \State construct the full loss-free DEM over all $X$- and $Z$-type
    detectors, and assign each mechanism $j$ a merged variable $y_j$
    with Pauli prior LLR $\lambda_j$
    \For{each measurement $m$}
    \State partition $m$'s candidate loss locations into loss classes
    $\mathcal{C}_m$ by their induced DEM mechanism sets and set
    $J_m\gets\bigcup_{c\in\mathcal{C}_m}c$
    \State compute class priors $\pi_c$ (\cref{app:class-priors})
    \EndFor
    \State build the target observable's matching graph and map each DEM
    mechanism $j$ to its matching edges $\ell$
  \end{algorithmic}
\end{algorithm}

\begin{algorithm}[t]
  \caption{\envelopeBP{} per-shot decoding}
  \label{alg:envelope-bp}
  \small
  \begin{algorithmic}[1]
    \Require preprocessed DEM, classes, and matching graph
    (\cref{alg:preprocessing}), syndrome $s$, and loss readouts $r$
    \Ensure predicted logical observable flip
    \State attach $\Psi_m$ (\cref{eq:factor}) to $y_j$ ($j\in J_m$)
    for every raised flag $r_m=1$, and initialize all messages to $0$
    with $M_j\gets\lambda_j$
    \For{$t=1,\dots,t_{\max}$}
    \label{alg:bp-begin}
    \For{each raised flag $m$, in parallel}\Comment{exclusivity factors}
    \State $L_{j\to m}$ for $j\in J_m$ via \cref{eq:factor-input}
    \State class weights $W_c$ via \cref{eq:class-weight}, then
    $L_{m\to j}$ for $j\in J_m$ via \cref{eq:message}
    \EndFor
    \State for every $j$ touched by a raised flag:
    $\Lambda_j$ via \cref{eq:intrinsic} and
    $M_j\gets\Lambda_j+\sum_{u\in N(j)}L_{u\to j}$
    \For{each check $u$}\Comment{standard BP check updates (\cref{eq:bp-check})}
    \State $L_{j\to u}\gets M_j-L_{u\to j}$ for
    $j\in N(u)$\label{alg:var-check}
    \State $\beta(L_{u\to j})\gets(-1)^{s_u}\prod_{j'\in
    N(u)\setminus\{j\}}\beta(L_{j'\to u})$\label{alg:check}
    \State $M_j\gets L_{j\to u}+L_{u\to j}$ for
    $j\in N(u)$\label{alg:posterior}
    \EndFor
    \EndFor
    \State set $q_j\gets 1/(1+e^{M_j})$, merge contributors to each matching
    edge $\ell$ into $q_\ell$ via \cref{eq:edge-merge}, and set
    $w_\ell\gets-\log q_\ell$
    \State \Return MWPM observable prediction on the matching
    detectors with edge weights $w_\ell$
  \end{algorithmic}
\end{algorithm}

\subsection{Decoding algorithm and projection onto matching}
\label{sec:decoder}
\label{sec:bm-output}

\Cref{alg:preprocessing,alg:envelope-bp} summarize offline circuit
preprocessing and per-shot decoding. Given syndrome $s$ and loss
readouts $r$, \envelopeBP{} attaches $\Psi_m$ (\cref{eq:factor}) to
each raised flag ($r_m=1$) and runs $t_{\max}$ BP sweeps.
Within each sweep, it uses a \emph{serial}
schedule~\cite{hocevar2004reduced,sharon2007efficient}: the checks update one
at a time, so later checks use the marginals already updated by earlier
ones. By
\cref{eq:class-weight,eq:message}, each sweep runs in time linear in
the number of DEM Tanner-graph edges plus
$\sum_{m:\,r_m=1}|\mathcal{C}_m|\,|J_m|$.

After BP, we project the output posterior LLRs $M_j$ onto the
matching graph for the target logical observable. Any mechanism $j$
flipping one or two matching detectors maps directly to the corresponding
boundary or interior edge $\ell$, whereas mechanisms flipping zero
matching detectors drop out after having shaped $M_j$ during BP. When a mechanism flips more
than two matching detectors (as occurs for cross-patch errors in
transversal-CNOT circuits), it is decomposed into graphlike one- and
two-detector parts as in Stim~\cite{gidney2021stim}, which preserves the
total observable flip. As in belief-matching~\cite{higgott2023improved},
each part inherits the posterior flip probability $q_j=1/(1+e^{M_j})$. We merge the posterior
flip probabilities $q_j$ of all mechanisms $j$ contributing to a
matching edge $\ell$ into an edge flip probability $q_\ell$ and matching
weight $w_\ell$ via the independent-XOR rule
\begin{equation}
  \label{eq:edge-merge}
  q_\ell=\frac12\Bigl[1-\prod_{j}(1-2q_j)\Bigr],
  \qquad w_\ell=-\log q_\ell,
\end{equation}
where the product runs over mechanisms $j$ contributing to edge $\ell$.
Because $1-2q_j$ is mechanism $j$'s bias $\Pr(0)-\Pr(1)$, multiplying
$1-2q_j$ gives the exact odd-parity bias $1-2q_\ell$ of independent flips
on $\ell$. Unlike the LLR weight $\log[(1-q_\ell)/q_\ell]$, which vanishes at
$q_\ell=1/2$ and turns negative for $q_\ell>1/2$, the weight
$w_\ell=-\log q_\ell$ used in belief-matching~\cite{higgott2023improved}
keeps edge weights non-negative across
$q_\ell\in(0,1)$ (vanishing only as $q_\ell\to 1$) and yields lower logical error rates in our simulations (\cref{app:ablations}). Finally,
PyMatching~\cite{higgott2022pymatching,higgott2025sparse} solves MWPM on
the restricted syndrome with weights $w_\ell$.

\section{Evaluation}
\label{sec:evaluation}

\subsection{Experimental setup}
\label{sec:setup}
\label{sec:em-baseline}
\label{sec:schedule-choice}

We study two fault-tolerant neutral-atom benchmark families under
alternating \midswapSC{}~\cite{liu2026achieving}, where every measured
atom is replaced by a fresh atom:
\begin{itemize}
  \item \textbf{Surface-code memory.} A single rotated surface-code patch
    initialized and measured in the $Z$ basis over $3d$ rounds.
    \defaultEM{} decodes on the $Z$-type detectors, whereas
    \envelopeBP{} runs BP on the full DEM before projecting onto the
    $Z$-type matching graph.
  \item \textbf{Repeated transversal CNOT.} Two \midswap{} patches
    (control~$0$, target~$1$) prepared and read out in the $Z$ basis over
    $3d$ rounds, with a noisy transversal
    CNOT~\cite{bluvstein2024logical,bluvstein2025architectural} from
    patch~$0$ to patch~$1$ after each of the first $3d-1$ rounds. We
    decode the final logical $Z_1$ observable. Following
    Ref.~\cite{cain2025fast}, the matching graph for $Z_1$ keeps only the
    $Z$-type detectors that track $Z_1$. Cross-patch mechanisms are
    decomposed into edges of this graph. \defaultEM{} decodes directly on
    this matching graph, whereas \envelopeBP{} runs BP on the full
    two-patch DEM before projecting onto it.
\end{itemize}

Following Ref.~\cite{liu2026achieving}, circuit-level noise is
parameterized by the total error rate $p$ and loss fraction
$\eta\in[0,1]$. Gates, resets, and idle steps undergo Pauli errors at
rate $p(1-\eta)$ and independent per-atom loss at rate $\eta p/2$, whereas
mid-round shuttling swaps are noiseless. Loss-resolving readout
misclassifies each atom in either direction with probability $\eta p/2$.
This produces false-positive flags ($r_m=1$ on surviving atoms) and
unflagged losses ($r_m=0$ on lost atoms)~\cite{liu2026achieving}. We
evaluate explicit factors for unflagged losses in \cref{app:unflagged}.

Atom loss accounted for over $40\%$ of physical errors in the surface-code
experiments of Bluvstein et al.~\cite{bluvstein2025architectural}, and
loss and leakage together would account for about $90\%$ of two-qubit gate
errors in $^{87}$Rb if Rydberg decay were the only error
source~\cite{yu2024processing}.
We therefore evaluate three noise settings---pure loss ($\eta=1$),
loss-dominant mixed noise ($\eta=0.8$), and balanced Pauli-loss noise
($\eta=0.5$)---both at fixed sub-threshold error rates $p$ and across
sweeps over $p$, with full numerical grids tabulated in
\cref{tab:main-results,tab:transversal-full,tab:crossings}.

On the target observable's matching graph, we run
\defaultEM{}~\cite{liu2026achieving} without parameter search.
\envelopeBP{} runs
\cref{alg:envelope-bp} with class priors $\pi_c$
(\cref{eq:classes-prior}) under a serial schedule for up to
$t_{\max}=5$ sweeps, stopping early to project the posterior LLRs $M_j$
if BP converges and otherwise projecting the mean of $M_j$ over all
$t_{\max}$ sweeps. \orAblation{} replaces each $\Psi_m$ in the same
pipeline with independent static priors that have the same marginal flip
probabilities as $\Psi_m$ (\cref{app:ablations}). The
\envelopeMLEDecoder{}~\cite{liu2026achieving} solves the all-detector
MILP across $d=5$--$13$ on memory and $d=3$--$11$ on the transversal
CNOT. For each code distance and noise setting, we evaluate all decoders on the
same $100{,}000$ test shots. In the error-rate sweeps, we sample each
decoder independently until it collects enough logical failures
(\cref{app:sampling,app:thresholds}). To normalize across
$3d$-round circuits of different code distances $d$, we report the
per-round LER $\plerRound=[1-(1-2\pler)^{1/(3d)}]/2$ throughout, where
$\pler$ is the LER of the whole $3d$-round block
(\cref{tab:main-results,tab:transversal-full}). If the logical observable flips
independently in each round with probability $\plerRound$, it is flipped
after $3d$ rounds with probability $\pler$.

\subsection{Logical error suppression across code distance}
\label{sec:main-results}
\label{sec:transversal}
\label{sec:ablation-exclusivity}
\label{sec:mle-comparison}

\begin{figure*}[t]
  \centering
  \includegraphics[width=\textwidth]{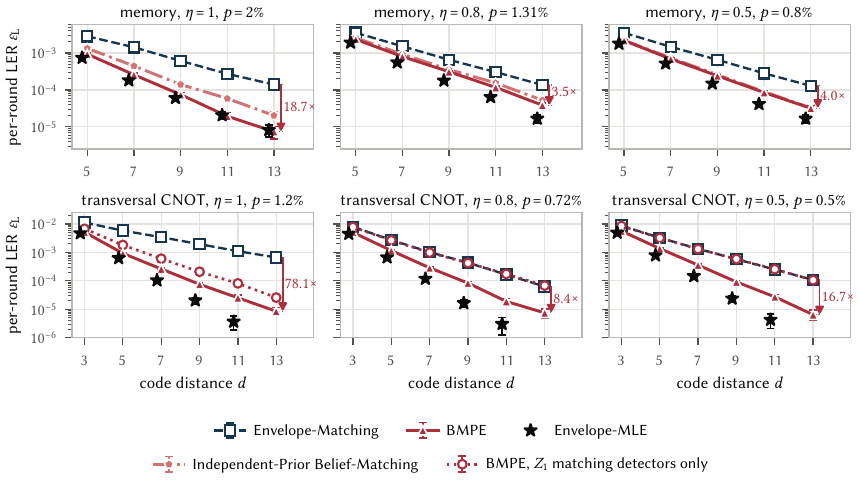}
  \caption{Per-round LER $\plerRound$ across code distance $d$ on
    surface-code memory (top, $d=5$--$13$) and repeated two-patch
    transversal CNOT decoding $Z_1$ (bottom, $d=3$--$13$), with
    ablations of loss exclusivity (\orAblation{}, top) and of the BP
    detector set ($Z_1$ matching detectors only, bottom). Arrows mark
    the reduction in $\plerRound$ from
    \defaultEM{} to \envelopeBP{} at $d=13$. Error bars and bracketed
    intervals throughout denote $95\%$ bootstrap intervals
  (\cref{app:sampling}).}
  \Description{Six log-scale panels arranged in two rows and three
    columns across pure loss, loss-dominant mixed noise, and balanced
    Pauli-loss noise. The top row shows per-round logical error rate on
    surface-code memory at distances five to thirteen, with arrows at
    distance thirteen marking 18.7x, 3.5x, and 4.0x reductions of BMPE
    relative to Envelope-Matching, and MILP stars through distance
    thirteen that lie close to BMPE at pure loss and below it under mixed
    noise. The bottom row shows two-patch transversal
    CNOT at distances three to thirteen, with arrows at distance thirteen
    marking 78.1x, 8.4x, and 16.7x reductions relative to
    Envelope-Matching, MILP stars evaluated through distance eleven, and
    BP restricted to the Z1 matching detectors improving at pure loss while
  overlapping Envelope-Matching under mixed noise.}
  \label{fig:ler-ratio}
\end{figure*}

In \cref{fig:ler-ratio}, we evaluate $\plerRound$ across code distance
$d$ at fixed sub-threshold error rates $p$ on both benchmark
families (\cref{tab:main-results,tab:transversal-full}). \envelopeBP{} has a
lower $\plerRound$ than \defaultEM{} for every circuit, code distance, and
noise setting, and its advantage generally widens with $d$. The one
exception is the transversal CNOT at $\eta=0.8$, where the reduction is
$8.8\times$ at $d=11$ and $8.4\times$ at $d=13$, a difference within the
statistical uncertainty. At $d=13$, the reduction is largest at pure
loss, reaching $18.7\times$ on
memory and $78.1\times$ on the transversal CNOT. Under mixed noise it is
$3.5\times$--$4.0\times$ on memory and $8.4\times$--$16.7\times$ on the
transversal CNOT.

\envelopeBP{} differs from \defaultEM{} in two ways: it enforces per-flag
exclusivity, and it runs BP on the full DEM. \Cref{fig:ler-ratio}
tests each ingredient by comparing \envelopeBP{} with \orAblation{}
(top row) and with \envelopeBP{} restricted to the $Z_1$ matching
detectors (bottom row). Further ablations appear in
\cref{app:ablations}.

Exclusivity matters most when loss dominates, because
\orAblation{} can still combine mutually exclusive loss locations of one
atom. At pure loss, $\Psi_m$ lowers $\plerRound$ relative to \orAblation{} by up
to $3.0\times$ on memory and $2.6\times$ on the transversal CNOT
(\cref{tab:main-results,tab:transversal-full}), without increasing the
runtime. The benefit generally shrinks as the loss fraction decreases. At
$\eta=0.5$, it is at most $1.07\times$ on memory and $1.36\times$ on the
transversal CNOT.

The full DEM matters most when background Pauli noise is present. At pure
loss, every flipped detector originates from a flagged atom, and BP on
the matching detectors alone already gives most of the gain. For
$\eta<1$, this restricted decoder is statistically
indistinguishable from \defaultEM{} for $d\ge7$, and full-DEM
\envelopeBP{} outperforms it by up to $16.4\times$ at
$d=13$. Under mixed noise, the decoder therefore needs both $X$- and
$Z$-type checks to distinguish detectors flipped by a loss from those
flipped by background Pauli errors.

\Cref{fig:ler-ratio} also shows the all-detector
\envelopeMLEDecoder{} (\cref{tab:milp-paired}). At $d=5$, \envelopeBP{} closes
$73\%$--$94\%$ of the per-round LER gap from \defaultEM{} to the MILP
across both circuits. On surface-code memory, its $\plerRound$ is
$0.91$--$2.31\times$ that of the MILP across $d=5$--$13$. The ratio
generally grows with $d$ under mixed noise, whereas at pure loss the two
decoders are statistically indistinguishable at $d=11$ and $d=13$. On the
transversal CNOT, the ratio grows from about $1.1\times$ at $d=3$ to
$6.2$--$6.9\times$ at $d=11$.

A plausible reason for the larger gap on the transversal CNOT is that cross-patch gates
add short cycles to the Tanner graph, which degrade BP, and create
correlations among matching edges that the projection onto independent
edge weights discards. On pure-loss memory at a higher $p$,
\envelopeBP{} even has fewer logical failures than the MILP at $d=13$
(\cref{app:higher-p}). This is possible because the MILP is not an
optimal decoder: it selects the single most likely error
pattern and does not sum the probabilities of all patterns that are
equivalent up to stabilizers. We solve each MILP to a $0.1\%$
relative optimality gap (\cref{app:sampling}).

\subsection{Sub-threshold scaling across physical error rates}
\label{sec:thresholds}

\begin{figure*}[t]
  \centering
  \includegraphics[width=\textwidth]{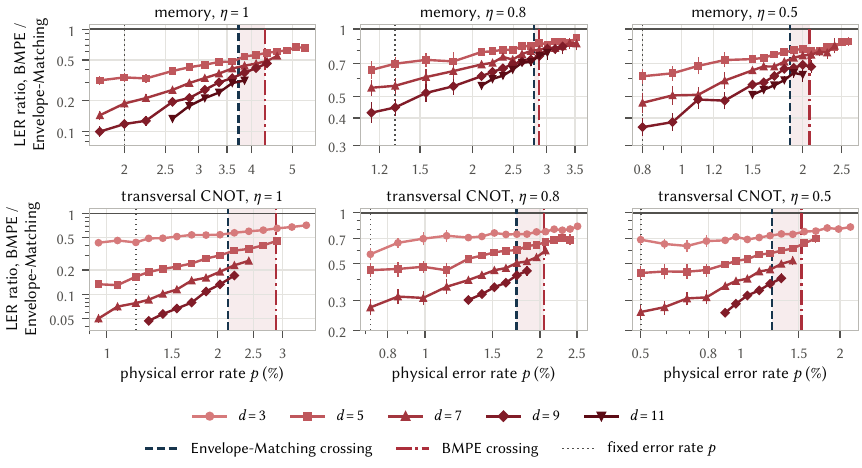}
  \caption{Per-round LER ratio of \envelopeBP{} to \defaultEM{} versus
    physical error rate $p$ (plotted where $\pler\le0.47$) on
    surface-code memory (top, $d=5$--$11$) and the repeated transversal
    CNOT (bottom, $d=3$--$9$), with an expanded vertical scale under
    mixed noise. Vertical
    lines mark the threshold crossings of the two largest distances
    (\cref{tab:crossings}) and the fixed error rates $p$ of
    \cref{fig:ler-ratio}. \Cref{fig:threshold-curves} shows the
  individual $\plerRound$ curves.}
  \Description{Ratio of the per-round logical error rates of BMPE and
    Envelope-Matching against physical error rate, one line per
    distance, for three noise settings, with the memory experiment
    in the top row and the transversal-CNOT circuit in the bottom row.
    In every panel, all ratios lie below one and the red dash-dot BMPE
    threshold crossing sits to the right of the blue dashed
  Envelope-Matching crossing.}
  \label{fig:below-threshold}
\end{figure*}

In \cref{fig:below-threshold}, we sweep the physical error rate $p$ up to
threshold for each noise setting (\cref{app:thresholds}). \envelopeBP{}
achieves a lower $\plerRound$ than \defaultEM{} at every plotted $(d,p)$
point, and its relative advantage generally grows as $p$ decreases and as $d$
increases. The lowest $\plerRound$ ratios are $0.099$ on memory and
$0.047$ on the transversal CNOT.

\begin{figure}[t]
  \centering
  \includegraphics[width=\linewidth]{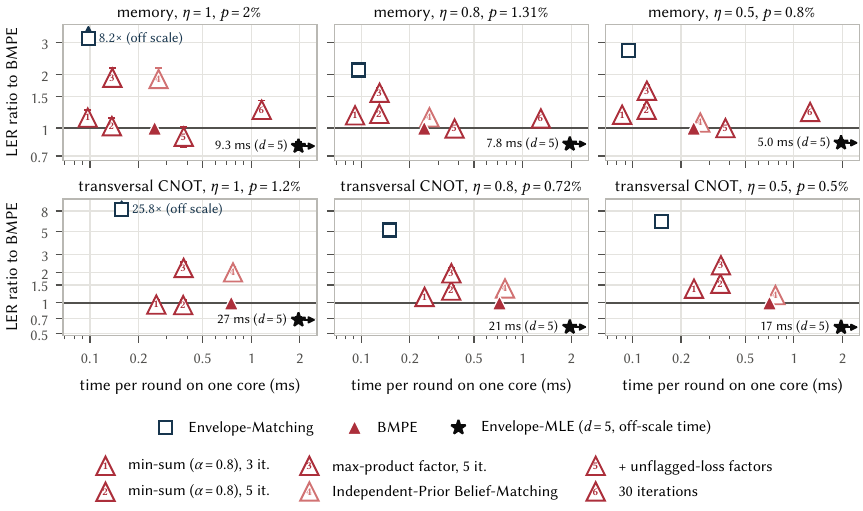}
  \caption{Per-round LER ratio relative to \envelopeBP{} versus
    single-core decoding time per syndrome round ($3d$-round shot time
    divided by $3d$, \cref{app:runtime}) across memory (top) and the
    transversal CNOT (bottom) at $d=9$. Numbered triangles denote
    \envelopeBP{} variants
    (\cref{tab:runtime}). Points beyond the axis range are drawn at
    the edge with
  their values. The \envelopeMLEDecoder{} is shown at $d=5$.}
  \Description{Six panels plot per-round logical error rate relative to
    BMPE against milliseconds per syndrome round at distance nine across
    three memory and three transversal-CNOT noise settings. BMPE is a
    filled red triangle at ratio one, six BMPE variants are shown as
    hollow numbered triangles 1 to 6, Envelope-Matching is a blue square
    in all six panels (pinned at the top at pure loss with 8.2x and
    25.8x), and distance-five Envelope-MLE is a black star pinned at the
  right edge with its milliseconds per round.}
  \label{fig:accuracy-cost}
\end{figure}

We also compare the \emph{threshold crossing} of each decoder, the error
rate $p$ at which the $\pler$ curves of two code distances intersect.
Below the crossing, the larger distance has the lower $\pler$; above it, the
larger distance no longer helps. The crossing is thus a finite-size
estimate of the threshold. \envelopeBP{} raises the crossing of the two
largest distances in all six settings (\cref{tab:crossings}). At
pure loss, it moves from $3.7\%$ to $4.3\%$ on memory and from
$2.1\%$ to $2.9\%$ on the transversal CNOT. Under mixed noise, it
increases by $1.03\times$--$1.23\times$.

\subsection{Decoding throughput and BMPE variants}
\label{sec:iteration-budget}
\label{sec:runtime}
\label{sec:speed}

In \cref{fig:accuracy-cost}, we evaluate the accuracy--throughput
trade-off across \envelopeBP{} variants and prior baselines on a single
CPU core (\cref{tab:runtime,app:runtime}). Whole-block \envelopeBP{}
takes less than $0.41$~ms per syndrome round on memory (through $d=11$)
and less than $0.79$~ms on the transversal CNOT (through $d=9$). At $d=5$, it is
$91\times$--$182\times$ faster than the all-detector MILP. The exact
$\Psi_m$ updates add negligible runtime compared with \orAblation{}
(variant~$4$).

High accuracy does not require standalone BP convergence: at pure-loss
memory $d=9$, BP converges within $5$ sweeps on fewer than $10\%$ of
shots, yet its soft posteriors still reduce $\plerRound$ by $8.2\times$
over \defaultEM{}. Accuracy depends only weakly on the sweep budget
near $t_{\max}=5$, and
five serial sweeps outperform ten sweeps of the parallel (flooding)
schedule with final-sweep posteriors on both circuits
(\cref{app:schedule,app:iterations}).
For tighter latency budgets, the sum-product check updates can be replaced with
normalized min-sum updates~\cite{chen2005reduced} while the $\Psi_m$
updates stay exact
(variants~$1$ and~$2$). This roughly halves the decoding time with a modest
loss of accuracy. Replacing $\Psi_m$ itself with a max-product
approximation (variant~$3$) degrades $\plerRound$ much more
(\cref{tab:runtime}).

\section{Related Work}
\label{sec:related}

\Cref{sec:prior-decoders} describes the atom-loss decoders that we
build on and compare with. This section covers other work on decoding
loss and on combining BP with matching.

When the locations of lost or erased qubits are known, surface codes
tolerate high loss rates~\cite{stace2009thresholds}, and linear or
almost-linear time decoders correct the resulting
erasures~\cite{delfosse2020linear,delfosse2021almost}. Fast erasure
decoders also exist for hypergraph product
codes~\cite{connolly2024fast}. Erasure
conversion~\cite{wu2022erasure} and loss-detection
units~\cite{perrin2024quantum} provide this location information during
the circuit. We instead consider loss that is detected only at
measurement, so each flag leaves several candidate locations. When the
two atoms of a gate tend to be lost together, their joint readouts narrow
down these candidates, which recent decoders exploit for surface
codes~\cite{perrin2026correlatedatomlossresource} and quantum LDPC
codes~\cite{murri2026maximally}. Our noise model assumes independent
losses.

Several recent works also enforce the exclusivity of candidate loss
locations. Pavlovich et al.~\cite{pavlovich2026erasure} study surface codes
whose leaked qubits skip their remaining gates, like the lost atoms here,
and decode them with a branch-and-bound search. The search first runs MWPM
with the candidate locations of each flag averaged. If the solution implies
that one qubit was lost twice, it fixes the location of that loss to each
candidate in turn and reruns MWPM. With suitable extraction circuits, this
recovers full-distance scaling at pure loss, but the authors report that the
decoder is very slow and leave fast, accurate decoding as an open problem.

Two concurrent works instead build the exclusivity into BP. Liu et
al.~\cite{liu2026practical} derive a loss-aware factor graph and combine BP
with a Transformer for real-time sliding-window decoding of the
$[[144,12,12]]$ gross code. Guo et al.~\cite{guo2026envelope} develop
\emph{Envelope-BP}, which adds nodes for the mutually exclusive responses of
a Pauli envelope to the factor graph of high-rate quantum LDPC codes. Both
works target quantum LDPC codes. \envelopeBP{} targets surface-code memory
and transversal-CNOT circuits. It attaches a closed-form factor to the
merged mechanisms of the loss-free DEM and passes the BP posteriors to a
single MWPM solve.

Neural decoders learn the effect of loss from simulated or experimental
data. They have been applied to surface
codes~\cite{bluvstein2025architectural,bonilla2025neural,wang2026ai,staples2026neural,chen2026learning,liang2026streaming}
and to bivariate bicycle
codes~\cite{staples2026neural,liang2026streaming}. On surface codes, two of
them come close to the accuracy of the
\envelopeMLEDecoder{}~\cite{staples2026neural,liang2026streaming}. Chen et
al.~\cite{chen2026learning} report logical error rates below those of
\defaultEM{} and of a more accurate variant that they build by adding
correlated matching. \envelopeBP{} needs no training, because its factors
follow directly from the circuit and its noise model.

BP has been combined with matching for Pauli noise in several ways.
Criger and Ashraf~\cite{criger2018multipath} use BP to set the edge weights
of MWPM on the surface code with noiseless syndrome measurement, and
belief-matching~\cite{higgott2023improved} does so under circuit-level
noise. BP can also correct the most likely errors before a matching decoder
handles the rest~\cite{caune2023belief}. Generalized BP decodes surface
codes without matching, again with noiseless syndrome
measurement~\cite{old2023generalized}. \envelopeBP{} extends belief-matching
to delayed atom loss.

\section{Discussion}
\label{sec:discussion}

By attaching a closed-form exclusivity factor $\Psi_m$ to merged DEM
variables, \envelopeBP{} enforces per-atom loss exclusivity in
$O(|\mathcal{C}_m|\,|J_m|)$ operations per flag without modifying the
loss-free DEM Tanner graph. The factor update is exact: it sums over all flip patterns that the
envelope allows, and BP with these updates recovers the exact posteriors
whenever the factor graph is a forest (\cref{prop:tree}). In our
benchmarks, \envelopeBP{} narrows the gap between static flag-reweighted
matching and global MILP decoding at a single-core cost below one
millisecond per round.

Several questions remain for theory and hardware deployment. Proving a
lower bound on the loss distance of
\envelopeBP{} remains open despite its steeper numerical scaling than
\defaultEM{}. Experimentally, moving beyond \midswapSC{} with noiseless
swaps and calibrated priors $\pi_c$ requires measuring sensitivity to
prior miscalibration, shuttling errors, and alternative replenishment
schedules. On
surface-code circuits, BP is approximate because each multi-mechanism
factor $\Psi_m$ closes length-$4$ or length-$6$ cycles through nearby
checks. Individual factors touch at most $10$--$12$ mechanisms on our
benchmarks, so region-based BP~\cite{yedidia2005constructing} over local
check neighborhoods could sharpen the marginal estimates.
Adapting \envelopeBP{} from whole-block decoding to
sliding-window decoding is also left to future work, where restricting BP updates to the neighborhoods of flipped detectors and raised flags, which are sparse below threshold, could further reduce per-round work.

\section{Code and Data Availability}
The simulation code, decoder implementations, experiment
configurations, and per-point numerical results are available at
\url{https://github.com/liupengy19/atomloss}.

\begin{acks}
  P.L. and U.A. are supported by NSF grants CCF-1901381, CCF-2115104,
  CCF-2119352, and CCF-2107241. We are grateful to Chameleon Cloud for
  providing the computing cycles needed for the experiments.

  We used Claude (Anthropic) and Codex (OpenAI) to help write and test the
  simulation and decoder code, run the simulations, analyze the data, and
  prepare the plotting scripts and figures. We also used them to edit the
  text. The authors reviewed the code, results, and text, and take full
  responsibility for the content of this paper.
\end{acks}

\bibliographystyle{ACM-Reference-Format}
\bibliography{main}
\appendix
\crefalias{section}{appendix}
\crefalias{subsection}{appendix}
\section{Tree exactness and model verification}
\label{app:proofs}

\subsection{Exactness of merged-variable BP on forests}
\label{app:proof-tree}

\begin{proposition}[Exactness on forests]
  \label{prop:tree}
  Let $\mathcal{G}$ be the bipartite graph with the merged variables
  $y_j$ on one side and the detector checks $u$ together with the
  raised-flag exclusivity factors $\Psi_m$ ($r_m=1$) on the other, with
  edges $(y_j,u)$ for $u\in N(j)$ and $(y_j,\Psi_m)$ for $j\in J_m$. If
  $\mathcal{G}$ is a forest whose longest simple path has $D$ edges,
  running \cref{alg:envelope-bp} (under either serial or flooding check
  updates) in exact arithmetic converges in $O(D)$ sweeps to the exact
  posterior LLRs $M_j=\log[P(y_j=0\mid s,r)/P(y_j=1\mid s,r)]$ under
  \cref{eq:joint}.
\end{proposition}

\begin{proof}
  Classic tree-BP
  proofs~\cite{pearl1988probabilistic,kschischang2001factor} rely only on
  the factor graph being acyclic and on each factor node returning its
  exact extrinsic marginal likelihood ratio from the incoming messages of
  its other neighbors, regardless of how that local marginalization is
  computed internally. It therefore suffices to verify that the expanded
  factor graph $\mathcal{G}_{\mathrm{exp}}$ of \cref{eq:joint} is a
  forest whose longest simple path has $O(D)$ edges, and that every local
  update in \cref{alg:envelope-bp} outputs the exact extrinsic
  sum-product message on $\mathcal{G}_{\mathrm{exp}}$.

  \emph{Acyclic expanded factor graph.}
  Form $\mathcal{G}_{\mathrm{exp}}$ from $\mathcal{G}$ by expanding each
  flag-touched variable $y_j$ as in \cref{fig:factor-messages}: attach a
  degree-$1$ leaf variable $e_j$ (carrying the unary Pauli prior LLR
  $\lambda_j$) to a local parity check $\oplus_j$ enforcing
  $y_j=e_j\oplus\bigoplus_{m}f_{m,j}$. Then replace each incident factor
  edge $(y_j,\Psi_m)$ by the three-edge path
  $y_j\text{---}\oplus_j\text{---}f_{m,j}\text{---}\Psi_m$ through the
  degree-$2$ binary indicator $f_{m,j}$. Variables $y_j$ untouched by
  raised flags keep their unary prior $\lambda_j$. Each raised flag $m$
  contributes a single factor node $\Psi_m$ connected to
  $\{f_{m,j}:j\in J_m\}$, as the class weights $W_c$ in
  \cref{eq:class-weight} decompose the sum over $\Psi_m$ algebraically
  rather than adding nodes to the graph. Attaching pendant leaves $e_j$
  and subdividing edges introduces no cycles and stretches any simple
  path by at most a constant factor, so $\mathcal{G}_{\mathrm{exp}}$ is
  also a forest whose longest simple path has $O(D)$ edges.

  \emph{Exactness of local messages.}
  As derived in \cref{sec:messages}, every node update in
  \cref{alg:envelope-bp} outputs that node's exact extrinsic sum-product
  message on $\mathcal{G}_{\mathrm{exp}}$.
  \Cref{eq:factor-input,eq:intrinsic} evaluate the parity check
  $\oplus_j$ (with leaf $e_j$ supplying $\lambda_j$ and degree-$2$
  variables $f_{m,j}$ forwarding messages unchanged).
  \Cref{eq:class-weight,eq:message} evaluate the exact extrinsic
  marginalization of $\Psi_m$ (accelerating the $2^{|J_m|-1}$-term sum to
  $O(|\mathcal{C}_m|\,|J_m|)$ operations without changing its output).
  Lines~\ref{alg:var-check}--\ref{alg:check} evaluate each detector check
  $u\in N(j)$. Because each sweep advances exact leaf-to-target messages
  across at least one factor or check node along every simple path of
  $\mathcal{G}_{\mathrm{exp}}$ (under either flooding or serial check
  updates), all incoming messages reach their exact subtree LLRs in
  $O(D)$ sweeps~\cite{pearl1988probabilistic,kschischang2001factor}, and
  $M_j=\Lambda_j+\sum_{u\in N(j)}L_{u\to j}$ equals the exact posterior
  LLR of $y_j$ under \cref{eq:joint}.
\end{proof}

Note that $\mathcal{G}$ is acyclic only when the error mechanisms
coupled by the same factor lie in distinct detector components, whereas
in surface-code Tanner graphs, multi-mechanism factors share nearby
detectors and close short cycles.

\subsection{Verification against circuit distributions}
\label{app:verification}

Because the Pauli envelope guarantees support containment
rather than exact probability matching~\cite{liu2026achieving}, we
compared the detector-observable distribution of \cref{eq:joint}
(conditioned on fixed lost atoms) against the exact distribution of the
gate-deleted stabilizer circuit simulated by Stim~\cite{gidney2021stim}
over all detectors at $d=5$. Without background Pauli noise, the uniform
within-class prior in \cref{eq:factor} reproduces the physical
gate-deleted distribution \emph{identically} (zero total-variation
distance) at every single-loss location on both the memory and
transversal-CNOT circuits. With background Pauli noise at our benchmark
error rates, the mechanisms that flip with probability $1/2$ remain the
same at every single-loss location, but the probabilities of the other
mechanisms change slightly. The reason is that \cref{eq:joint} keeps the Pauli
noise that acts on the lost atom after its loss. The resulting total-variation distance
is at most $1.9\%$ in the settings we tested.
Under simultaneous multi-atom losses,
\cref{eq:joint} continues to cover every physically reachable
detector-observable outcome. In a minority of these configurations, it also
allows outcomes that the physical circuit cannot produce, typically when the
envelopes of the lost atoms overlap.

\section{Simulation protocol and additional numerical results}
\label{app:numerics}

\subsection{Class construction and priors}
\label{app:class-priors}

Each nontrivial generator in the envelope of a candidate loss location is
a single-qubit $X$ or $Z$ operator placed along the path of the lost atom through the circuit (\cref{sec:atom-loss,fig:envelope-circuit}b,c) and is matched to the
error mechanism of the loss-free DEM with the same detector-observable
pattern. Under circuit-level depolarizing and readout-flip noise (with a small Pauli error rate of $10^{-8}p$ kept at $\eta=1$, \cref{app:sampling}), every
single-qubit Pauli fault with a nontrivial detector-observable pattern
already has positive background probability. Every nontrivial envelope
generator therefore maps to an existing mechanism of the loss-free DEM, and
no additional variables are needed. Under a restricted noise model that
omits some single-qubit Pauli faults, any unmatched pattern would be added
with its Pauli prior clipped to $10^{-13}$.

Ordering the candidate loss locations $K_m$ of measurement $m$
chronologically, location $k$ triggers a
loss independently with probability $p^{\mathrm{loss}}_k$, with only the earliest
trigger taking physical effect, while the readout misreports whether the atom is present independently with probability $\varepsilon_r$. Let
$c(k)\subseteq J_m$ be the DEM mechanism set induced by location $k$, and
include an empty class $\varnothing\in\mathcal{C}_m$ for a false-positive
readout ($r_m=1$ with no atom loss). Bayes' rule conditioned on a raised flag ($r_m=1$) gives the class priors
\begin{equation}
  \label{eq:classes-prior}
  \begin{aligned}
    \pi_c &\propto (1-\varepsilon_r)\sum_{k\in K_m:\,c(k)=c}
    p^{\mathrm{loss}}_k\prod_{k'<k}(1-p^{\mathrm{loss}}_{k'}),\\
    \pi_\varnothing &\propto \varepsilon_r\prod_{k\in K_m}(1-p^{\mathrm{loss}}_k),
  \end{aligned}
\end{equation}
normalized over $c\in\mathcal{C}_m$. Each nonempty class sums the
first-loss probabilities of its constituent locations weighted by a
true-positive readout. The prior $\pi_\varnothing$ is the probability that the atom survives all locations and the
readout is a false positive.

\subsection{Noise model, sampling, and statistical analysis}
\label{app:sampling}

Following Ref.~\cite{liu2026achieving}, the circuit-level noise model is
parameterized by the total error rate $p$ and loss fraction
$\eta\in[0,1]$, with $p_{\mathrm{pauli}}=p(1-\eta)$. Every CNOT
(including transversal CNOTs) is followed by two-qubit depolarizing
noise of probability $p_{\mathrm{pauli}}$ and independent atom loss of
probability $\eta p/2$ per participating atom. Resets are followed and
measurements preceded by single-qubit flips of probability
$p_{\mathrm{pauli}}$, and idling data qubits undergo single-qubit
depolarizing noise of probability $p_{\mathrm{pauli}}$. Resets and idle
steps lose the atom with probability $\eta p/2$ (measurements do not),
mid-round shuttling swaps are noiseless, and loss-resolving readout
misclassifies each atom symmetrically with probability
$\varepsilon_r=\eta p/2$. At $\eta=1$ (pure loss), a background rate $p_{\mathrm{pauli}}=10^{-8}p$ keeps loss-free DEM priors finite.
Let $\bar w$ be the mean loss-free edge weight. For each candidate
location of each raised flag, \defaultEM{} assigns weight $0$ to the flip
of the lost atom's own measurement and $0.25\bar w$ to other time-like
edges, which join detectors at the same position in different rounds. All
remaining edges, including boundary edges, receive $0.5\bar w$. The factors $0.25$ and $0.5$ follow
Ref.~\cite{liu2026achieving}. Parallel contributions are merged with
the independent-XOR rule of \cref{eq:edge-merge}. Simulations use Stim~\cite{gidney2021stim},
PyMatching~\cite{higgott2022pymatching,higgott2025sparse},
Gurobi~\cite{gurobi}, and
Numba~\cite{lam2015numba}. For the \envelopeMLEDecoder{}
baseline~\cite{liu2026achieving}, Gurobi solves each all-detector MILP
on a single thread to a $0.1\%$ relative objective gap across all $30$
evaluated settings ($d=5$--$13$ on memory and $d=3$--$11$ on the
transversal CNOT).

For each shot, our two-stage Monte Carlo sampler first draws true losses
independently with probabilities $p^{\mathrm{loss}}_k$, deletes all subsequent gates on
lost atoms, and replaces their measurements with uniformly random bits. Conditioned
on each realized loss configuration, it draws two independent
Pauli-noise shots and applies symmetric readout errors of probability
$\varepsilon_r$ to the true loss indicators. For each code distance
and noise setting, we evaluate all decoders on the
same $100{,}000$ test shots ($50{,}000$ loss configurations $\times$ $2$
shots), whereas below-threshold sweeps
draw independent shots. Because the two Pauli shots sharing a
loss configuration are correlated, all error bars and bracketed intervals
report $95\%$ bootstrap confidence intervals resampled over loss
configurations.

\subsection{Problem dimensions and flag statistics}
\label{app:dimensions}

\begin{table}[!t]
  \caption{Dimensions of the memory decoding problem across code
    distances: total detectors ($X$- and $Z$-type), measurements, candidate loss locations, merged mechanism variables
    in the full circuit DEM, and variable-check Tanner-graph edges
    (independent of $\eta$), followed by the mean number of raised
  flags per test shot at the three memory noise settings.}
  \label{tab:graph-sizes}
  \centering
  \begin{tabular}{lccccc}
    \toprule
    & $d=5$ & $d=7$ & $d=9$ & $d=11$ & $d=13$ \\
    \midrule
    Detectors ($Z$ and $X$) & $372$ & $1{,}032$ & $2{,}200$ &
    $4{,}020$ & $6{,}636$ \\
    Measurements & $397$ & $1{,}081$ & $2{,}281$ & $4{,}141$ & $6{,}805$ \\
    Loss locations & $3{,}237$ & $9{,}005$ & $19{,}273$ & $35{,}337$
    & $58{,}493$ \\
    Mechanism variables & $5{,}821$ & $17{,}800$ & $40{,}047$ &
    $75{,}730$ & $128{,}017$ \\
    Factor-graph edges & $17{,}892$ & $56{,}850$ & $130{,}400$ &
    $249{,}486$ & $425{,}052$ \\
    \midrule
    Flags per shot, $\eta=1$ & $34.4$ & $95.6$ & $204.2$ & $374.1$ & $618.6$ \\
    Flags per shot, $\eta=0.8$ & $18.5$ & $51.4$ & $109.9$ & $201.0$
    & $332.7$ \\
    Flags per shot, $\eta=0.5$ & $7.2$ & $20.0$ & $42.6$ & $78.1$ & $129.1$ \\
    \bottomrule
  \end{tabular}
\end{table}

\Cref{tab:graph-sizes} summarizes the full-DEM memory factor graphs.
On memory, every mechanism flips at most two $Z$-type
detectors, so no decomposition is needed to build the matching graph. On
the transversal CNOT, cross-patch mechanisms that flip more than two
$Z_1$ matching detectors are decomposed into parts that flip one or two.
Individual exclusivity factors remain bounded in size across all code
distances. On memory, each measurement has at most $10$ nonempty classes,
touches $|J_m|\le 10$ error mechanisms, and includes at most $4$
mechanisms per class. On the transversal CNOT, these bounds are $12$
nonempty classes, $|J_m|\le 12$ mechanisms, and $6$ mechanisms per class.
False-positive flags account for roughly $10\%$--$11\%$ of raised flags
on memory.

\subsection{Complete logical error rates}
\label{app:full-results}

\begin{table}[!t]
  \caption{Complete $3d$-round block LERs (\%) across the fifteen memory
    settings ($100{,}000$ shared test shots per row), together
    with block-LER ratios relative to \defaultEM{} (EM). Unflagged-loss factors are evaluated at $d=5$--$9$ (dashes denote unevaluated
  $d=11,13$ unflagged-loss cells).}
  \label{tab:main-results}
  \centering
  \setlength{\tabcolsep}{4.5pt}
  \resizebox{\linewidth}{!}{%
    \begin{tabular}{lll c cc cc c c}
      \toprule
      & & & \makecell{Envelope-\\Matching}
      & \multicolumn{2}{c}{\makecell{Independent-Prior\\Belief-Matching}}
      & \multicolumn{2}{c}{\envelopeBP{}}
      & \makecell{\envelopeBP{} +\\unflagged-loss}
      & Envelope-MLE \\
      \cmidrule(lr){4-4}\cmidrule(lr){5-6}\cmidrule(lr){7-8}\cmidrule(lr){9-9}\cmidrule(lr){10-10}
      $\eta$ & $p$ & $d$ & LER & LER & ratio to EM & LER & ratio to EM &
      LER & LER \\
      \midrule
      $1$ & $2\%$ & $5$ & $4.064$ & $1.962$ & $0.483\;[0.462,0.503]$
      & $1.376$ & $0.339\;[0.320,0.356]$ & $1.455$ & $1.095$ \\
      &  & $7$ & $2.904$ & $0.924$ & $0.318\;[0.298,0.340]$
      & $0.537$ & $0.185\;[0.170,0.202]$ & $0.547$ & $0.379$ \\
      &  & $9$ & $1.623$ & $0.377$ & $0.232\;[0.208,0.257]$
      & $0.201$ & $0.124\;[0.107,0.142]$ & $0.180$ & $0.163$ \\
      &  & $11$ & $0.890$ & $0.193$ & $0.217\;[0.185,0.249]$
      & $0.064$ & $0.072\;[0.055,0.090]$ & -- & $0.068$ \\
      &  & $13$ & $0.540$ & $0.079$ & $0.146\;[0.116,0.180]$
      & $0.029$ & $0.054\;[0.034,0.075]$ & -- & $0.032$ \\
      \midrule
      $0.8$ & $1.31\%$ & $5$ & $5.018$ & $3.704$ & $0.738\;[0.720,0.756]$
      & $3.377$ & $0.673\;[0.656,0.692]$ & $3.378$ & $2.770$ \\
      &  & $7$ & $3.088$ & $1.903$ & $0.616\;[0.592,0.640]$
      & $1.649$ & $0.534\;[0.511,0.557]$ & $1.648$ & $1.151$ \\
      &  & $9$ & $1.732$ & $0.951$ & $0.549\;[0.520,0.580]$
      & $0.829$ & $0.479\;[0.450,0.508]$ & $0.825$ & $0.480$ \\
      &  & $11$ & $0.992$ & $0.506$ & $0.510\;[0.470,0.553]$
      & $0.384$ & $0.387\;[0.352,0.425]$ & -- & $0.210$ \\
      &  & $13$ & $0.526$ & $0.205$ & $0.390\;[0.340,0.443]$
      & $0.150$ & $0.285\;[0.243,0.331]$ & -- & $0.065$ \\
      \midrule
      $0.5$ & $0.8\%$ & $5$ & $5.000$ & $3.222$ & $0.644\;[0.626,0.663]$
      & $3.128$ & $0.626\;[0.607,0.644]$ & $3.129$ & $2.603$ \\
      &  & $7$ & $2.984$ & $1.515$ & $0.508\;[0.485,0.531]$
      & $1.422$ & $0.477\;[0.455,0.500]$ & $1.422$ & $1.077$ \\
      &  & $9$ & $1.726$ & $0.689$ & $0.399\;[0.371,0.428]$
      & $0.642$ & $0.372\;[0.345,0.400]$ & $0.642$ & $0.400$ \\
      &  & $11$ & $0.918$ & $0.294$ & $0.320\;[0.285,0.359]$
      & $0.280$ & $0.305\;[0.270,0.341]$ & -- & $0.137$ \\
      &  & $13$ & $0.499$ & $0.127$ & $0.255\;[0.212,0.302]$
      & $0.124$ & $0.249\;[0.207,0.294]$ & -- & $0.065$ \\
      \bottomrule
    \end{tabular}%
  }
\end{table}

\Cref{tab:main-results} lists the $3d$-round block LERs across all
fifteen surface-code memory settings ($d=5$--$13$, $100{,}000$ shared
test shots per row) corresponding to the per-round curves in
\cref{fig:ler-ratio}. It also gives the block-LER ratios relative to
\defaultEM{}, the block LERs of the all-detector \envelopeMLEDecoder{}, and
results with the optional unflagged-loss factors of \cref{app:unflagged}
at $d=5$--$9$.

\begin{table}[!t]
  \caption{Complete $3d$-round block LERs (\%) across the eighteen
    transversal-CNOT settings ($100{,}000$ shared test shots per
    row), with block-LER ratios relative to \defaultEM{} (EM). ``$Z_1$
    detectors only''
    restricts BP to the $Z_1$ matching detectors used by \defaultEM{},
    whereas all other BP decoders run over all $X$- and $Z$-type
    detectors of both patches. The \envelopeMLEDecoder{} is
    evaluated through $d=11$ (dashes denote
    unevaluated cells).}
  \label{tab:transversal-full}
  \centering
  \setlength{\tabcolsep}{4.5pt}
  \resizebox{\linewidth}{!}{%
    \begin{tabular}{lll c c cc cc c}
      \toprule
      & & & \makecell{Envelope-\\Matching}
      & \makecell{Independent-Prior\\Belief-Matching}
      & \multicolumn{2}{c}{\envelopeBP{}}
      & \multicolumn{2}{c}{\makecell{\envelopeBP{},\\$Z_1$ detectors only}}
      & Envelope-MLE \\
      \cmidrule(lr){4-4}\cmidrule(lr){5-5}\cmidrule(lr){6-7}\cmidrule(lr){8-9}\cmidrule(lr){10-10}
      $\eta$ & $p$ & $d$ & LER & LER & LER & ratio to EM & LER &
      ratio to EM & LER \\
      \midrule
      $1$ & $1.2\%$ & $3$ & $9.282$ & $5.418$
      & $4.472$ & $0.482\;[0.468,0.495]$
      & $5.773$ & $0.622\;[0.607,0.636]$ & $4.096$ \\
      &  & $5$ & $8.071$ & $2.199$
      & $1.369$ & $0.170\;[0.160,0.179]$
      & $2.666$ & $0.330\;[0.318,0.343]$ & $0.935$ \\
      &  & $7$ & $6.720$ & $0.997$
      & $0.547$ & $0.081\;[0.074,0.089]$
      & $1.245$ & $0.185\;[0.175,0.196]$ & $0.218$ \\
      &  & $9$ & $4.997$ & $0.404$
      & $0.203$ & $0.041\;[0.035,0.046]$
      & $0.560$ & $0.112\;[0.103,0.122]$ & $0.055$ \\
      &  & $11$ & $3.520$ & $0.216$
      & $0.083$ & $0.024\;[0.018,0.029]$
      & $0.267$ & $0.076\;[0.067,0.085]$ & $0.012$ \\
      &  & $13$ & $2.514$ & $0.073$
      & $0.033$ & $0.013\;[0.009,0.018]$
      & $0.100$ & $0.040\;[0.032,0.048]$ & -- \\
      \midrule
      $0.8$ & $0.72\%$ & $3$ & $6.678$ & $4.707$
      & $4.370$ & $0.654\;[0.638,0.670]$
      & $6.558$ & $0.982\;[0.967,0.997]$ & $3.911$ \\
      &  & $5$ & $3.949$ & $1.965$
      & $1.707$ & $0.432\;[0.413,0.451]$
      & $3.830$ & $0.970\;[0.948,0.992]$ & $0.993$ \\
      &  & $7$ & $2.096$ & $0.790$
      & $0.596$ & $0.284\;[0.263,0.308]$
      & $2.026$ & $0.967\;[0.933,1.001]$ & $0.248$ \\
      &  & $9$ & $1.154$ & $0.310$
      & $0.224$ & $0.194\;[0.169,0.220]$
      & $1.127$ & $0.977\;[0.929,1.028]$ & $0.044$ \\
      &  & $11$ & $0.542$ & $0.121$
      & $0.062$ & $0.114\;[0.087,0.144]$
      & $0.571$ & $1.054\;[0.975,1.141]$ & $0.010$ \\
      &  & $13$ & $0.243$ & $0.030$
      & $0.029$ & $0.119\;[0.078,0.168]$
      & $0.264$ & $1.086\;[0.964,1.224]$ & -- \\
      \midrule
      $0.5$ & $0.5\%$ & $3$ & $7.342$ & $5.069$
      & $4.869$ & $0.663\;[0.648,0.679]$
      & $7.098$ & $0.967\;[0.953,0.981]$ & $4.269$ \\
      &  & $5$ & $4.687$ & $2.147$
      & $2.010$ & $0.429\;[0.412,0.446]$
      & $4.626$ & $0.987\;[0.969,1.006]$ & $1.165$ \\
      &  & $7$ & $2.731$ & $0.809$
      & $0.745$ & $0.273\;[0.254,0.292]$
      & $2.673$ & $0.979\;[0.951,1.006]$ & $0.306$ \\
      &  & $9$ & $1.536$ & $0.293$
      & $0.246$ & $0.160\;[0.140,0.180]$
      & $1.555$ & $1.012\;[0.973,1.055]$ & $0.064$ \\
      &  & $11$ & $0.817$ & $0.103$
      & $0.090$ & $0.110\;[0.088,0.134]$
      & $0.837$ & $1.025\;[0.967,1.083]$ & $0.014$ \\
      &  & $13$ & $0.417$ & $0.034$
      & $0.025$ & $0.060\;[0.038,0.086]$
      & $0.409$ & $0.981\;[0.893,1.073]$ & -- \\
      \bottomrule
    \end{tabular}%
  }
\end{table}

\Cref{tab:transversal-full} lists the corresponding $3d$-round block
LERs across all eighteen repeated transversal-CNOT settings ($d=3$--$13$,
$100{,}000$ shared test shots per row), including BP restricted to the
$Z_1$ matching detectors. Pooled across the twelve $d=3$--$9$
transversal-CNOT points, running \envelopeBP{} on the full DEM yields
$0.537\;[0.531,0.544]$ times the LER of restricting BP to the $Z_1$
matching detectors and $0.704\;[0.697,0.711]$ times that of running BP on
all $Z$-type detectors of both patches (omitting $X$-type checks).

\begin{table}[!t]
  \caption{Comparisons with the all-detector \envelopeMLEDecoder{} (MILP)
    across code distances on surface-code memory (left, $d=5$--$13$) and
    the two-patch transversal CNOT (right, $d=3$--$11$), reporting the
    MILP per-round LER $\plerRound$ ($\times 10^{-4}$) and the per-round
  LER ratio \envelopeBP{}\,/\,MILP on the same shots.}
  \label{tab:milp-paired}
  \centering
  \setlength{\tabcolsep}{5pt}
  \begin{tabular}{ll cc @{\hspace{16pt}} ll cc}
    \toprule
    \multicolumn{4}{c}{Surface-code memory} &
    \multicolumn{4}{c}{Repeated transversal CNOT} \\
    \cmidrule(r){1-4}\cmidrule(l){5-8}
    $d$ & $\eta$ &
    \makecell{MILP $\plerRound$\\($\times 10^{-4}$)} &
    \makecell{\envelopeBP{}\,/\,MILP\\(per-round)} &
    $d$ & $\eta$ &
    \makecell{MILP $\plerRound$\\($\times 10^{-4}$)} &
    \makecell{\envelopeBP{}\,/\,MILP\\(per-round)} \\
    \midrule
    $5$ & $1$ & $7.38$ & $1.26\;[1.20,1.32]$
    & $3$ & $1$ & $47.26$ & $1.10\;[1.07,1.12]$ \\
    & $0.8$ & $18.96$ & $1.23\;[1.19,1.26]$
    & & $0.8$ & $45.05$ & $1.12\;[1.10,1.15]$ \\
    & $0.5$ & $17.79$ & $1.21\;[1.17,1.24]$
    & & $0.5$ & $49.34$ & $1.15\;[1.12,1.17]$ \\
    \addlinespace[2pt]
    $7$ & $1$ & $1.81$ & $1.42\;[1.29,1.56]$
    & $5$ & $1$ & $6.29$ & $1.47\;[1.39,1.56]$ \\
    & $0.8$ & $5.54$ & $1.44\;[1.37,1.52]$
    & & $0.8$ & $6.68$ & $1.73\;[1.64,1.83]$ \\
    & $0.5$ & $5.18$ & $1.32\;[1.26,1.39]$
    & & $0.5$ & $7.85$ & $1.74\;[1.65,1.83]$ \\
    \addlinespace[2pt]
    $9$ & $1$ & $0.605$ & $1.23\;[1.05,1.45]$
    & $7$ & $1$ & $1.04$ & $2.52\;[2.23,2.87]$ \\
    & $0.8$ & $1.79$ & $1.73\;[1.60,1.88]$
    & & $0.8$ & $1.18$ & $2.41\;[2.14,2.72]$ \\
    & $0.5$ & $1.49$ & $1.61\;[1.47,1.76]$
    & & $0.5$ & $1.46$ & $2.44\;[2.21,2.73]$ \\
    \addlinespace[2pt]
    $11$ & $1$ & $0.206$ & $0.94\;[0.68,1.28]$
    & $9$ & $1$ & $0.204$ & $3.70\;[2.91,4.96]$ \\
    & $0.8$ & $0.638$ & $1.83\;[1.61,2.09]$
    & & $0.8$ & $0.163$ & $5.10\;[3.94,6.98]$ \\
    & $0.5$ & $0.416$ & $2.05\;[1.75,2.42]$
    & & $0.5$ & $0.237$ & $3.85\;[3.12,4.89]$ \\
    \addlinespace[2pt]
    $13$ & $1$ & $0.082$ & $0.91\;[0.58,1.41]$
    & $11$ & $1$ & $0.036$ & $6.92\;[4.30,13.8]$ \\
    & $0.8$ & $0.167$ & $2.31\;[1.84,2.98]$
    & & $0.8$ & $0.030$ & $6.20\;[3.60,13.7]$ \\
    & $0.5$ & $0.167$ & $1.91\;[1.52,2.44]$
    & & $0.5$ & $0.042$ & $6.43\;[4.18,12.3]$ \\
    \bottomrule
  \end{tabular}
\end{table}

\Cref{tab:milp-paired} reports per-round LERs and per-round ratios
against the all-detector \envelopeMLEDecoder{} across all $30$ evaluated
MILP settings ($d=5$--$13$ on memory and $d=3$--$11$ on the transversal
CNOT).

\subsection{Flooding versus serial schedules}
\label{app:schedule}

Under a flooding (parallel) schedule, all detector checks update
simultaneously from the previous sweep's messages, whereas the serial
schedule used by \envelopeBP{} updates checks one at a time so that later checks within the same sweep immediately incorporate earlier
checks' updated messages. We compare \envelopeBP{} ($5$ serial sweeps, posteriors $M_j$ averaged
across sweeps) with a flooding decoder that runs $10$ sweeps and uses the
posteriors of the final sweep. Over $d=5$--$9$, \envelopeBP{} has $2.8\%$
fewer logical failures on memory and $24\%$ fewer on the transversal CNOT,
with half as many sweeps. If the flooding decoder also averages the
posteriors over its $10$ sweeps, \envelopeBP{} still has $5.1\%$ fewer
failures on the transversal CNOT, whereas the flooding decoder has $1.7\%$
fewer on memory.

\ifarxiv\else\clearpage\fi %
\subsection{BP iteration budget and averaging window}
\label{app:iterations}

\begin{figure}[!t]
  \centering
  \includegraphics[width=\linewidth]{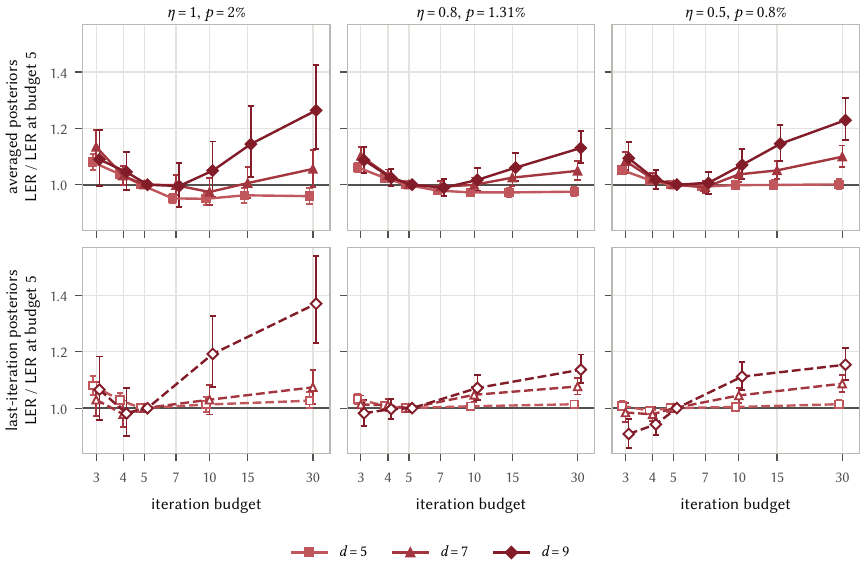}
  \caption{Memory LER of \envelopeBP{} as a function of the
    maximum iteration budget $t_{\max}\in\{3,4,5,7,10,15,30\}$,
    normalized to the $t_{\max}=5$ result under the same readout rule
    on the $100{,}000$ shared test shots of \cref{tab:main-results}
    (one column per noise setting, with slight horizontal offsets for
    clarity). Top row (solid lines, filled markers): matching
    weights from posteriors averaged over all iterations run
    ($t_{\max}=5$ is \envelopeBP{}). Bottom row (dashed lines, open
    markers): matching weights from the final iteration, measured at
    $t_{\max}\in\{3,4,5,10,30\}$ (dashed segments span unmeasured
  intermediate budgets $7$ and $15$).}
  \Description{Logical error rate relative to a budget of five
    iterations against the BP iteration budget, for budgets 3 to 30
    including 4, in two rows of three panels, one column per noise
    setting and one color per distance, with the top row using averaged
  posteriors and the bottom row last-iteration posteriors.}
  \label{fig:iterations}
\end{figure}

In \cref{fig:iterations}, BP stops early whenever it converges ($M_j<0$
reproduces $s$). At $\eta=1$, $d=9$, fewer than $10\%$ of shots converge
within $5$ sweeps. Across the nine memory settings, posteriors averaged
across sweeps exhibit a shallow optimum at $t_{\max}=5$--$7$, and
final-sweep posteriors likewise degrade away from $t_{\max}=5$. Averaging
over sweeps $1$--$5$ versus $3$--$5$ leaves overall memory accuracy
unchanged while lowering transversal-CNOT failures by $3.5\%$. \envelopeBP{} therefore uses
$t_{\max}=5$ and averages over all sweeps.

\ifarxiv\else\clearpage\fi %
\subsection{Decoding throughput and approximate message rules}
\label{app:runtime}

\begin{table}[!t]
  \caption{Single-core runtime and approximate message-rule comparison
    on surface-code memory across \defaultEM{}, \envelopeBP{}
    (sum-product, $5$ serial sweeps, averaging posteriors across
    sweeps), \envelopeBP{} with unflagged-loss factors, and four
    variants using final-sweep posteriors: sum-product checks ($5$
    sweeps), normalized min-sum checks ($\alpha=0.8$, $5$ or $3$
    sweeps), and unnormalized min-sum checks ($\alpha=1$) paired with a
    max-product exclusivity factor ($5$ sweeps). Top block: mean
    milliseconds per whole $3d$-round shot over $1{,}000$ shots that are
    separate from the test shots (median of two to three runs), followed by worst-case mean
    time per round at the largest timed distances (unflagged-loss
    factors were not timed on the transversal CNOT). Bottom block:
  $3d$-round block LER (\%) on the $100{,}000$ shared test shots.}
  \label{tab:runtime}
  \centering
  \small
  \renewcommand{\arraystretch}{0.93}
  \setlength{\tabcolsep}{2.8pt}
  \begin{tabular}{@{}cc ccccccc@{}}
    \toprule
    $\eta$ & $d$ & \makecell{Envelope-\\Matching} &
    \envelopeBP{} & \makecell{+ unflagged-\\loss factors} &
    \makecell{Sum-product,\\final sweep} &
    \makecell{Min-sum,\\$5$ it.} & \makecell{Min-sum,\\$3$ it.} &
    \makecell{Max-\\product} \\
    \midrule
    \multicolumn{9}{@{}l}{\emph{Time per shot (ms)}} \\
    $1$ & $5$ & $0.55$ & $0.77$ & $1.23$ & $0.68$ & $0.47$ & $0.38$ & $0.47$ \\
    & $7$ & $1.36$ & $2.87$ & $4.37$ & $2.50$ & $1.61$ & $1.16$ & $1.61$ \\
    & $9$ & $2.64$ & $6.80$ & $10.30$ & $5.99$ & $3.69$ & $2.62$ & $3.72$ \\
    \addlinespace[1.5pt]
    $0.8$ & $5$ & $0.54$ & $0.85$ & $1.40$ & $0.81$ & $0.47$ & $0.37$
    & $0.46$ \\
    & $7$ & $1.34$ & $2.91$ & $4.58$ & $2.55$ & $1.53$ & $1.10$ & $1.53$ \\
    & $9$ & $2.59$ & $6.64$ & $10.23$ & $5.89$ & $3.50$ & $2.47$ & $3.51$ \\
    \addlinespace[1.5pt]
    $0.5$ & $5$ & $0.53$ & $0.83$ & $1.37$ & $0.72$ & $0.44$ & $0.34$
    & $0.43$ \\
    & $7$ & $1.33$ & $2.81$ & $4.56$ & $2.48$ & $1.44$ & $1.04$ & $1.45$ \\
    & $9$ & $2.55$ & $6.47$ & $10.17$ & $5.69$ & $3.31$ & $2.33$ & $3.32$ \\
    \addlinespace[1.5pt]
    \multicolumn{2}{@{}l}{Memory $d=11$ (ms/round)} &
    $0.143$ & $0.398$ & $0.642$ &
    $0.372$ & $0.215$ & $0.150$ & $0.215$ \\
    \multicolumn{2}{@{}l}{CNOT $d=9$ (ms/round)} &
    $0.157$ & $0.789$ & \text{--} &
    $0.665$ & $0.379$ & $0.260$ & $0.381$ \\
    \midrule
    \multicolumn{9}{@{}l}{\emph{$3d$-round block LER (\%)}} \\
    $1$ & $5$ & $4.064$ & $1.376$ & $1.455$ & $1.325$ & $1.381$ &
    $1.462$ & $1.695$ \\
    & $7$ & $2.904$ & $0.537$ & $0.547$ & $0.567$ & $0.580$ & $0.610$
    & $0.821$ \\
    & $9$ & $1.623$ & $0.201$ & $0.180$ & $0.213$ & $0.206$ & $0.230$
    & $0.383$ \\
    \addlinespace[1.5pt]
    $0.8$ & $5$ & $5.018$ & $3.377$ & $3.378$ & $3.275$ & $3.479$ &
    $3.555$ & $3.850$ \\
    & $7$ & $3.088$ & $1.649$ & $1.648$ & $1.688$ & $1.766$ & $1.788$
    & $2.230$ \\
    & $9$ & $1.732$ & $0.829$ & $0.825$ & $0.893$ & $0.994$ & $0.976$
    & $1.299$ \\
    \addlinespace[1.5pt]
    $0.5$ & $5$ & $5.000$ & $3.128$ & $3.129$ & $3.138$ & $3.280$ &
    $3.300$ & $3.502$ \\
    & $7$ & $2.984$ & $1.422$ & $1.422$ & $1.506$ & $1.616$ & $1.601$
    & $1.940$ \\
    & $9$ & $1.726$ & $0.642$ & $0.642$ & $0.732$ & $0.811$ & $0.762$
    & $1.034$ \\
    \bottomrule
  \end{tabular}
\end{table}

Single-core timings were measured on an AMD EPYC~7763 processor at the
fixed-$p$ settings. Across all tested noise settings, \envelopeBP{}
averages less than $0.41$~ms per round on memory (through $d=11$) and less than
$0.79$~ms on the transversal CNOT (through $d=9$), with $99$th-percentile
times below $0.44$~ms and $0.86$~ms per round. The $d=5$ MILP takes
$5.0$--$27$~ms per round (\cref{fig:accuracy-cost}).

\Cref{tab:runtime} also compares the exact sum-product updates with two
approximations. Normalized min-sum~\cite{chen2005reduced} replaces the
product in line~\ref{alg:check} of \cref{alg:envelope-bp} by
$L_{u\to j}\gets\alpha\,(-1)^{s_u}\prod_{j'}\operatorname{sgn}(L_{j'\to u})
\allowbreak\min_{j'}|L_{j'\to u}|$ over $j'\in N(u)\setminus\{j\}$, and we use
$\alpha=0.8$ with exact $\Psi_m$ updates. The second variant uses
unnormalized min-sum ($\alpha=1$) and also replaces the sums in $\Psi_m$
by maxima (max-product). Normalized min-sum checks with exact $\Psi_m$
updates roughly halve decoding time while increasing logical failures by
$3\%$--$7\%$ across both circuits, whereas approximating $\Psi_m$ itself
via max-product increases logical failures by roughly $25\%$. \envelopeBP{} uses the
exact updates, which already take less than a millisecond per round.

\subsection{Ablation details and unflagged losses}
\label{app:ablations}
\label{app:unflagged}

To isolate the contribution of per-flag exclusivity in
\cref{fig:ler-ratio,fig:accuracy-cost}, \orAblation{} replaces each
exclusivity factor $\Psi_m$ in the \envelopeBP{} pipeline with static,
independent Bernoulli priors matched to the marginal flip
probabilities $\frac12\sum_{c\ni j}\pi_c$ of $\Psi_m$, which are the values that
\cref{eq:message} gives without incoming evidence ($\nu_j=1$). In the three-class example of \cref{eq:example},
\orAblation{} fixes the flip probabilities of mechanisms~$1$, $2$,
and~$3$ at $1/6$, $1/6$, and $1/2$ regardless of incoming evidence,
so mechanism~$2$ stays likely even when the syndrome shows that~$1$ flipped,
although the two exclude each other.

On the shared $100{,}000$ test shots at each of the nine $d=5$--$9$
memory settings, we change one component of \envelopeBP{} at a time and report the
total number of failures over the nine settings relative to \envelopeBP{} (the pooled ratio):
\begin{itemize}
    \setlength{\itemsep}{2pt}
  \item \emph{LLR matching weights.} Using $\log[(1-q_\ell)/q_\ell]$
    rather than $-\log q_\ell$~\cite{higgott2023improved} gives pooled
    ratio $1.031\;[1.021,1.040]$ ($+9.0\%$ failures at $\eta=1$).
  \item \emph{Restricting BP to $Z$-type detectors.} Restricting
    \envelopeBP{} to $Z$-type checks raises the pooled failure
    ratio to $1.720$ $[1.697,1.745]$ on the full DEM's $Z$ restriction
    and $1.754$ $[1.730,1.779]$ on the graphlike $Z$-only DEM. Disabling
    $\Psi_m$ gives $1.01$--$1.10\times$ \defaultEM{} for $\eta<1$ and
    $0.30$--$0.52\times$ at $\eta=1$.
  \item \emph{Unflagged-loss factors ($r_m=0$).} Attaching an analogous
    exclusivity factor with $r_m=0$-conditioned priors (swapping
    $1-\varepsilon_r$ and $\varepsilon_r$ in \cref{eq:classes-prior}) to
    every unraised measurement changes overall memory failures by less
    than $1\%$ while increasing runtime by $1.5\times$--$1.65\times$
    (\cref{tab:main-results,tab:runtime}).
\end{itemize}

\subsection{Below-threshold sweeps and crossing analysis}
\label{app:thresholds}

\begin{table}[!t]
  \caption{Summary of below-threshold sweeps and finite-size crossings
    for the two largest adjacent distance pairs: $(7,9)$ and $(9,11)$
    on memory, and $(5,7)$ and $(7,9)$ on the transversal CNOT.
    Crossing $p$: range across the two distance pairs (a single number
      when both pairs round identically or when the smaller pair yields
    only a lower bound). Crossing ratio: crossing $p$ of \envelopeBP{}
    divided by that of \defaultEM{} for each pair, with $>$ denoting a
    lower bound when the smaller pair of \envelopeBP{} does not cross
  below $\pler=0.47$.}
  \label{tab:crossings}
  \centering
  \setlength{\tabcolsep}{4pt}
  \begin{tabular}{ll c cc cc}
    \toprule
    & & & \multicolumn{2}{c}{Crossing $p$ (\%)} &
    \multicolumn{2}{c}{Crossing ratio} \\
    \cmidrule(lr){4-5}\cmidrule(lr){6-7}
    Circuit & $\eta$ & Swept $p$ (\%) & \makecell{Envelope-\\Matching} &
    \envelopeBP{} &
    smaller pair & larger pair \\
    \midrule
    Memory & $1$ & $1.75$--$5.35$ & $3.7$--$3.8$ & $4.3$--$4.5$ &
    $1.19$ & $1.15$ \\
    & $0.8$ & $1.15$--$3.53$ & $2.8$--$3.0$ & $2.9$--$3.1$ & $1.05$ & $1.03$ \\
    & $0.5$ & $0.80$--$2.60$ & $1.9$ & $2.1$ & $>1.19$ & $1.12$ \\
    \midrule
    Transversal CNOT & $1$ & $0.95$--$3.48$ & $2.1$ & $2.9$ & $>1.50$
    & $1.35$ \\
    & $0.8$ & $0.72$--$2.51$ & $1.7$--$1.9$ & $2.0$--$2.3$ & $1.23$ & $1.18$ \\
    & $0.5$ & $0.50$--$2.15$ & $1.2$--$1.3$ & $1.5$ & $>1.27$ & $1.23$ \\
    \bottomrule
  \end{tabular}
\end{table}

\Cref{tab:crossings} summarizes the error-rate sweeps comparing
\envelopeBP{} against \defaultEM{} on memory ($d=5,7,9,11$) and the
transversal CNOT ($d=3,5,7,9$). At each swept error rate $p$, each
decoder is sampled independently until collecting at least $500$ logical
failures in the sub-threshold tail ($1{,}500$ near threshold) or reaching
$10^6$ shots.

\ifarxiv\else\clearpage\fi %
\begin{figure}[!t]
  \centering
  \includegraphics[width=\textwidth]{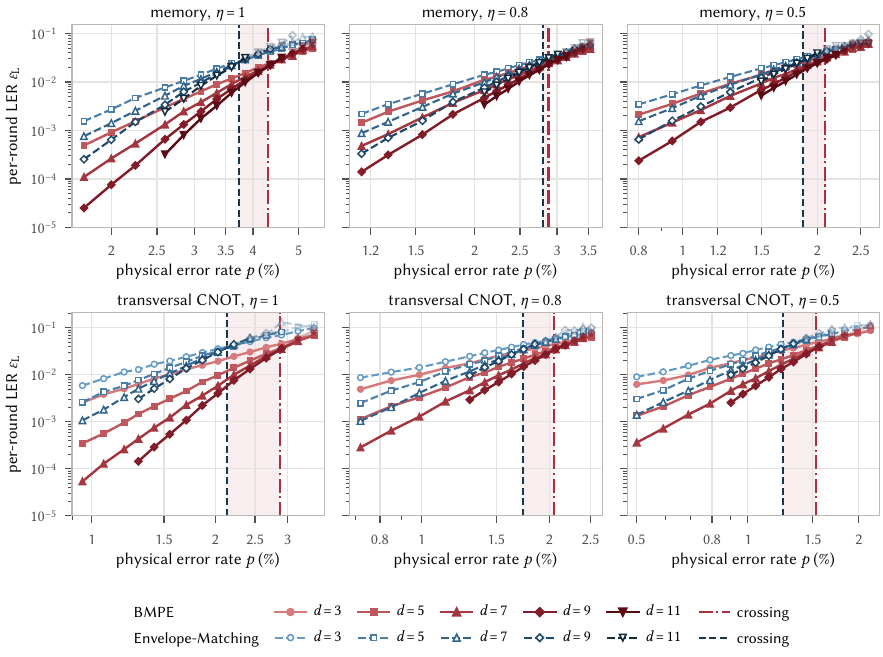}
  \caption{Per-round LER $\plerRound$ across error-rate sweeps ($3d$
    rounds) for memory ($d=5,7,9,11$, top) and the two-patch
    transversal CNOT ($d=3,5,7,9$, bottom), comparing \envelopeBP{}
    (red, solid, filled markers) with \defaultEM{}
    (blue, dashed, open markers). Vertical lines mark the crossings of the
    two largest distances (\cref{tab:crossings}). Faded
    markers indicate points with $0.47<\pler<0.5$ excluded from
    crossing fits, while points with $\pler\ge0.5$ are omitted. On
    memory, the $d=9$ and $d=11$ curves of \defaultEM{} nearly overlap
  near threshold, broadening those crossing intervals.}
  \Description{Per-round logical error rate against physical error
    rate for four distances and two decoders at three noise
    settings, for the memory experiment (top) and the
    transversal-CNOT circuit (bottom), with vertical blue dashed and
    red dash-dot lines marking the threshold crossings of
  Envelope-Matching and BMPE.}
  \label{fig:threshold-curves}
\end{figure}

For each pair of adjacent distances, we fit $\ln\plerRound$ as a quadratic
function of $\ln p$ by maximum likelihood, assuming binomially
distributed failure counts, and take the crossing of the two fits. The
fits use the grid points with $\pler\le0.47$ that lie within a factor of $0.7$--$1.45$
of the error rate where the sampled curves first cross. These $3d$-round crossings sit near $\pler\approx0.37$--$0.44$ and shift
with distance. On pure-loss memory, for example, the crossings of the pairs
$(5,7)$, $(7,9)$, and $(9,11)$ are $4.80\%$, $4.47\%$, and $4.30\%$ for
\envelopeBP{}, and $3.94\%$, $3.77\%$, and $3.73\%$ for \defaultEM{}. Some
smaller-distance pairs of \envelopeBP{} do not intersect below
$\pler=0.47$, and \cref{tab:crossings} reports these as lower bounds. The
largest pair has a crossing within the fitted range for both decoders in
all six settings (\cref{fig:threshold-curves}).

\ifarxiv\else\clearpage\fi %
\subsection{Higher-error-rate memory sensitivity check}
\label{app:higher-p}

\begin{table}[!t]
  \caption{Higher-$p$ surface-code memory sensitivity check
    ($p=2.60\%$, $1.55\%$, and $0.95\%$ at $\eta=1$, $0.8$, and $0.5$),
    kept separate from the main benchmark settings of
    \cref{tab:main-results}. Columns report shared sample size $N$,
    failure counts for \defaultEM{} (EM),
    \envelopeBP{}, and the all-detector MILP, the MILP per-round LER
    $\plerRound$ ($\times 10^{-4}$), and the per-round ratio
  \envelopeBP{}\,/\,MILP.}
  \label{tab:higher-p}
  \centering
  \setlength{\tabcolsep}{4.5pt}
  \begin{tabular}{lll r rrr cc}
    \toprule
    $d$ & $\eta$ & $p$ & $N$ & EM & \envelopeBP{} & MILP &
    \makecell{MILP $\plerRound$\\($\times 10^{-4}$)} &
    \makecell{\envelopeBP{}\,/\,MILP\\(per-round)} \\
    \midrule
    $5$ & $1$ & $2.60\%$ & $100{,}000$ & $10{,}410$ & $4{,}396$ &
    $3{,}782$ & $26.15$ & $1.17\;[1.14,1.20]$ \\
    & $0.8$ & $1.55\%$ & $100{,}000$ & $7{,}947$ & $5{,}813$ &
    $4{,}977$ & $34.83$ & $1.18\;[1.15,1.21]$ \\
    & $0.5$ & $0.95\%$ & $100{,}000$ & $7{,}954$ & $5{,}223$ &
    $4{,}509$ & $31.40$ & $1.17\;[1.14,1.19]$ \\
    \addlinespace[2pt]
    $7$ & $1$ & $2.60\%$ & $100{,}000$ & $9{,}808$ & $2{,}710$ &
    $2{,}215$ & $10.78$ & $1.23\;[1.18,1.28]$ \\
    & $0.8$ & $1.55\%$ & $100{,}000$ & $5{,}874$ & $3{,}631$ &
    $2{,}763$ & $13.52$ & $1.33\;[1.28,1.37]$ \\
    & $0.5$ & $0.95\%$ & $100{,}000$ & $5{,}728$ & $2{,}859$ &
    $2{,}228$ & $10.84$ & $1.29\;[1.25,1.34]$ \\
    \addlinespace[2pt]
    $9$ & $1$ & $2.60\%$ & $100{,}000$ & $8{,}637$ & $1{,}734$ &
    $1{,}559$ & $5.86$ & $1.11\;[1.06,1.17]$ \\
    & $0.8$ & $1.55\%$ & $100{,}000$ & $4{,}164$ & $2{,}109$ &
    $1{,}488$ & $5.59$ & $1.43\;[1.36,1.50]$ \\
    & $0.5$ & $0.95\%$ & $100{,}000$ & $3{,}860$ & $1{,}637$ &
    $1{,}054$ & $3.94$ & $1.56\;[1.48,1.65]$ \\
    \addlinespace[2pt]
    $11$ & $1$ & $2.60\%$ & $24{,}576$ & $1{,}804$ & $258$ & $265$ &
    $3.30$ & $0.97\;[0.84,1.12]$ \\
    & $0.8$ & $1.55\%$ & $24{,}576$ & $769$ & $350$ & $184$ & $2.29$
    & $1.91\;[1.68,2.20]$ \\
    & $0.5$ & $0.95\%$ & $24{,}576$ & $587$ & $197$ & $114$ & $1.41$
    & $1.73\;[1.48,2.07]$ \\
    \addlinespace[2pt]
    $13$ & $1$ & $2.60\%$ & $24{,}576$ & $1{,}476$ & $147$ & $236$ &
    $2.49$ & $0.62\;[0.51,0.74]$ \\
    & $0.8$ & $1.55\%$ & $24{,}576$ & $486$ & $187$ & $79$ & $0.83$
    & $2.38\;[1.94,2.99]$ \\
    & $0.5$ & $0.95\%$ & $24{,}576$ & $449$ & $110$ & $67$ & $0.70$
    & $1.64\;[1.32,2.09]$ \\
    \bottomrule
  \end{tabular}
\end{table}

Closer to threshold, each shot contains more raised flags. To compare
\envelopeBP{} with the \envelopeMLEDecoder{} in this regime,
\cref{tab:higher-p} evaluates a separate set of higher-$p$ memory settings ($p=2.60\%$, $1.55\%$, and $0.95\%$ at
$\eta=1$, $0.8$, and $0.5$) across $d=5$--$13$ under the same $0.1\%$ MILP
objective tolerance as \cref{tab:milp-paired}. Across $d=5$--$11$,
$\plerRound$ of \envelopeBP{} is $0.97$--$1.91\times$ that of
the MILP. At $d=13$, \envelopeBP{} incurs fewer logical failures than
the MILP at pure loss ($0.62\times$) but more under mixed noise
($1.64$--$2.38\times$).

\end{document}